# Ultrafast Free-Electron Spatiotemporal Vortices via Matched Space–Time Lensing

Yiming Pan[1†], Zirui Zhao[1], Danni Chen[1], Ruizhe Wang[2], Kangpeng Wang[2†], Zhu-Jun Wang[1].

[1] State Key Laboratory of Quantum Functional Materials, Center for Transformative Science and School of Physical Science and Technology, ShanghaiTech University, Shanghai 200031, China

[2] Department of Advanced Optical and Microelectronic Equipment, Shanghai Institute of Optics and Fine Mechanics, Chinese Academy of Sciences, Shanghai, China

**Abstract.**

Spatiotemporal vortices exhibit phase winding in space and time and carry transverse orbital angular momentum (OAM). Optical pulse shapers now routinely generate such vortices, yet how to form and focus their free-electron counterparts in an electron microscope remains open. Because free electrons disperse in vacuum, their spatial and temporal foci generally do not coincide. Here we show theoretically how matched space–time lensing brings a free-electron spatiotemporal vortex to a sharp focus. In photon-induced near-field electron microscopy (PINEM), a chirped spatiotemporal optical vortex of charge $\ell$ imprints its phase winding on an electron wavepacket while acting as a time lens. Selecting the $n$th energy sideband isolates an electron vortex of charge $n\ell$. The imprinted chirp enables temporal compression through vacuum dispersion. Matching the magnetic focal length to the temporal focal distance then brings the spatial and temporal foci to the same sample plane. At this common focus, the wavepacket aspect ratio and electron energy continuously tune the transverse OAM. Even at normal incidence, the electron OAM lies parallel to the sample surface, opening a route to ultrafast probes of in-plane chiral and magnetic excitations.

In a conventional electron vortex beam, the phase winds around the propagation axis, so the orbital angular momentum (OAM) points along the beam [1–3]. Pulsed wavepackets allow a different geometry. In the plane defined by transverse position $x$ and arrival time $\tau$, the phase can wind around a dark core where the wave amplitude vanishes. Such a spatiotemporal vortex carries intrinsic OAM perpendicular to its motion [4, 5]. In optics, spatiotemporal vortices [6] can now be generated with controlled topological charge and handedness using pulse shapers [7]. Bringing this topology to free electrons would place their OAM in the sample plane even at normal incidence.

Photon-induced near-field electron microscopy (PINEM) offers a direct way to sculpt quantum electron wavepackets through coherent photon exchange with light [8, 9]. Driving PINEM with a spatial optical vortex, for instance, imprints longitudinal OAM onto individual electron energy sidebands [10]. Shaped near fields can also focus electrons in space and time [11], while a chirped laser pulse acts as a time lens that compresses a selected sideband during vacuum drift [12]. Yet focusing a free-electron spatiotemporal vortex poses a distinct challenge. Because free electrons disperse in vacuum, the spatial and temporal foci can lie in different planes, distorting the vortex core. How, then, can we generate a free-electron spatiotemporal vortex and focus it in both space and time at the sample?

In this Letter, we solve this problem through matched space–time lensing (Fig. 1). At an electron-transparent film, a chirped spatiotemporal optical vortex imprints both an $x$–$\tau$ phase winding and a quadratic temporal phase onto the electron wavepacket. With the appropriate chirp, the selected sideband compresses in vacuum as the faster components at the rear of the wavepacket catch up with the slower ones at the front. Matching the focal length of a magnetic lens to this temporal focal distance brings the wavepacket to a common spatial and temporal focus at the sample. The optical charge $\ell$ and sideband order $n$ fix the electron vortex charge $m = n\ell$, while the wavepacket aspect ratio and beam energy continuously tune the transverse OAM (Figs. 2 and 3). At fixed $n$, reversing the optical charge reverses the electron OAM without changing the beam energy or focal position. Finally, we propose a time-gated interferometric measurement that reveals the vortex winding through forked space–time fringes (Fig. 4).

## Space–time lensing of electron wavepackets

Consider a free electron traveling along $+z$ with mean speed $v_{\mathrm{e}}$, Lorentz factor $\gamma$, total energy $E_0 = \gamma m_{\mathrm{e}} c^2$, and carrier wave number $k_0 = \gamma m_{\mathrm{e}} v_{\mathrm{e}}/\hbar$. Factoring out the carrier $\exp[i(k_0 z - E_0 t/\hbar)]$, we write the scalar wavepacket envelope as $\psi(x, y, \tau; z)$ in terms of the arrival time $\tau = t - z/v_{\mathrm{e}}$ relative to the pulse center. We work in the paraxial, narrowband limit and neglect spin–orbit coupling. During a vacuum drift of length $L$, each spectral component $\exp[i(\mathbf{k}_\perp \cdot \mathbf{r}_\perp - \Omega\tau)]$ acquires a phase $L[-k_\perp^2/(2k_0) + \beta_{2,\mathrm{e}}\Omega^2/2]$, where $\mathbf{k}_\perp$ is the transverse wave vector and $\Omega = (E - E_0)/\hbar$ is the frequency detuning. Relativistic kinematics gives $\beta_{2,e} = -\hbar/(\gamma^3 m_{\mathrm{e}} v_{\mathrm{e}}^3) < 0$ for the group-velocity dispersion (Supplemental Material [13], Note S1). Because $k_0|\beta_{2,e}| = (\gamma v_{\mathrm{e}})^{-2}$, rescaling the arrival time as $\xi_\parallel = \gamma v_{\mathrm{e}} \tau$ yields the symmetric propagation equation

$$\partial_z \psi = \frac{i}{2k_0}\left(\partial_x^2 + \partial_y^2 + \partial_{\xi_\parallel}^2\right)\psi. \tag{1}$$

To quadratic order, transverse diffraction and temporal dispersion obey the same propagation law in these scaled coordinates.

At $z = 0$, a shaped 800-nm laser pulse drives PINEM at an electron-transparent film [Fig. 1(a)]. The phase of the dimensionless PINEM coupling $g(x, y, \tau)$ consists of a spatiotemporal vortex phase $\ell\theta$ and a quadratic temporal phase $-\tau^2/(2\phi_{\mathrm{TL}})$. Here $\theta = \arg(x + i\eta\tau)$, $\eta > 0$ converts time to length, and $\phi_{\mathrm{TL}}$ is the signed chirp parameter. Factoring out the $n$th sideband carrier $e^{-in\omega_{\mathrm{L}}\tau}$ at laser angular frequency $\omega_{\mathrm{L}}$ gives the outgoing sideband envelope [9],

$$\psi_n(0^+) = \psi_{\mathrm{in}} J_n(2|g|)\exp\left[in\ell\theta - \frac{in\tau^2}{2\phi_{\mathrm{TL}}}\right]. \tag{2}$$

The Bessel factor $J_n(2|g|)$ sets the local amplitude, while the sideband order $n$ multiplies both phase terms. Energy filtering at $\Delta E = n\hbar\omega_{\mathrm{L}}$ selects an electron vortex of charge $m = n\ell$ [Fig. 1(c)]. All subsequent arrival times $\tau$ are measured relative to the group delay of this selected sideband.

The quadratic temporal phase in Eq. (2) acts as a time lens by imparting a frequency shift that varies linearly with arrival time, $\delta\Omega_{\mathrm{lens}} = -\partial_\tau\Phi_{\mathrm{lens}} = n\tau/\phi_{\mathrm{TL}}$. Over a vacuum drift of length $L$, dispersion turns this chirp into a relative arrival-time shift $\delta\tau = \beta_{2,e}L\,\delta\Omega_{\mathrm{lens}}$. Temporal focusing occurs when this shift compensates for the initial arrival-time offset, $\tau + \delta\tau = 0$, giving $\beta_{2,e}L = -\phi_{\mathrm{TL}}/n$. Immediately after the film, an antisymmetric magnetic doublet imparts the spatial phase $-k_0(x^2 + y^2)/(2f_m)$ and focuses the beam at $L = f_m$ with no net Larmor rotation. The electron wavepacket therefore reaches a common spatial and temporal focus at the sample when

$$L = f_m = -\frac{\phi_{\mathrm{TL}}}{n\beta_{2,e}}, \qquad \frac{n}{\phi_{\mathrm{TL}}} > 0. \tag{3}$$

At this plane, the magnetic and temporal lens phases cancel the terms in the vacuum Fresnel phase that are quadratic in the input coordinates. The sample plane is thus a Fourier plane in both space and time. For a separable $y$ profile, the focal $x$–$\tau$ wavepacket is a scaled two-dimensional Fourier transform of $\psi_{\mathrm{in}}J_n(2|g|)e^{im\theta}$ up to a smooth quadratic output phase (Supplemental Material, Notes S3 and S4).

We illustrate this scheme for a 20-keV ultrafast electron column. At this energy, strong vacuum dispersion ($\beta_{2,e} = -190.6\ \mathrm{fs}^2/\mathrm{m}$) enables meter-scale temporal focusing without auxiliary magnetic dispersers. Stretching a 10-fs laser pulse to 50 fs with positive chirp sets $\phi_{\mathrm{TL}} = 184.1\ \mathrm{fs}^2$ and places the $n = +1$ common focus at $L = f_m = 0.966$ m [Fig. 1(a),(b)]. At fixed chirp, the $n = +2$ sideband requires half the magnetic focal length and drift distance ($L = f_m = 0.483$ m), whereas reversing the optical chirp brings the $n = -1$ loss sideband to focus at the original 0.966-m plane.

## Programmable vortex synthesis and transverse OAM

Matched focusing preserves the vortex charge $m = n\ell$ imprinted at the film. For $\eta = \gamma v_{\mathrm{e}}$, we write $x + i\gamma v_{\mathrm{e}}\tau = \rho e^{i\varphi}$ at the film and $x_f + i\gamma v_{\mathrm{e}}\tau_f = \rho_f e^{i\varphi_f}$ at the focus. For an input sideband of the form $A(\rho)e^{im\varphi}$, the two-dimensional Fourier transform preserves the angular dependence $e^{im\varphi_f}$, while the radial envelope undergoes a Hankel transform of order $|m|$ (Supplemental Material, Note S4). At fixed charge and focusing conditions, the input radial envelope $A(\rho)$ thus determines the radius and width of the bright ring at focus.

To benchmark the numerical propagation in Fig. 2, we prescribe Laguerre–Gaussian (LG) input sidebands with radial profiles $A(\rho) \propto (\rho/\sigma_0)^{|m|}\exp[-(\rho/\sigma_0)^2]$ and matched widths $\sigma_0 = \sigma_{x0} = \gamma v_{\mathrm{e}}\sigma_{\tau 0}$. At $y_f = 0$, the Hankel transform yields a self-similar LG vortex,

$$\psi_n(\rho_f, \varphi_f) = \mathcal{N}_m\left(\frac{\rho_f}{\sigma_f}\right)^{|m|}\exp\left[-\frac{\rho_f^2}{\sigma_f^2} + im\varphi_f + i\Phi_{\mathrm{res}}\right]. \tag{4}$$

Here $\sigma_f = 2L/(k_0\sigma_0)$ is the Gaussian envelope radius, $\mathcal{N}_m$ is a normalization constant, and $\Phi_{\mathrm{res}} = k_0\rho_f^2/(2L)$ is the residual quadratic phase. At 20 keV and $\ell = +1$, the $n = +1$ gain sideband contracts nearly fivefold in both space and time while retaining its $2\pi$ phase winding [Fig. 2(a–c)]. The Gaussian envelope widths at focus are $\sigma_f = 0.734\ \mu\mathrm{m}$ and $\sigma_{\tau f} = 8.67$ fs. For sidebands projected from a single

PINEM field, the Bessel weights in Eq. (2) shift the ring peaks outward without changing the vortex charges (Supplemental Material, Table S1).

With the time lens off, the $n = +1$ sideband focuses in space but disperses freely in time. The resulting phase mismatch distorts the ring into two lobes separated by a tilted intensity trough, within which the phase singularity survives [Fig. 2(d)]. Restoring matched lensing for the $n = +2$ sideband produces a tighter ring with a $4\pi$ phase winding at $L = f_m = 0.483$ m [Fig. 2(e)]. Reversing the optical chirp brings the $n = -1$ loss sideband to focus at the original 0.966-m plane with a $-2\pi$ phase winding [Fig. 2(f)]. For both gain orders, numerical propagation including third-order vacuum dispersion reproduces the peak-normalized intensity profiles from Eq. (4) at $\tau = 0$ with a maximum absolute deviation below $4.4 \times 10^{-5}$ [Fig. 2(g)].

We evaluate the intrinsic transverse OAM about the wavepacket centroid at a fixed laboratory time $t$. With the longitudinal displacement $\zeta = z - v_{\mathrm{e}}t = -v_{\mathrm{e}}\tau$, the transverse OAM operator reads $\hat{L}_y = -i\hbar(\zeta\,\partial_x - x\,\partial_\zeta)$. The laboratory aspect ratio at focus is $a = \sigma_{xf}/(v_{\mathrm{e}}\sigma_{\tau f}) = \gamma\chi$, where $\chi = \sigma_{xf}/(\gamma v_{\mathrm{e}}\sigma_{\tau f})$ is the aspect ratio in the scaled plane. We consider vortex modes whose amplitude is radially symmetric in the normalized coordinates $u = x/\sigma_{xf}$ and $w = \zeta/(v_{\mathrm{e}}\sigma_{\tau f})$, with vortex phase $m \arg(u - iw)$. The residual quadratic phase $\Phi_{\mathrm{res}}$ makes no contribution to the OAM by symmetry. Angular averaging of the two terms in $\hat{L}_y/\hbar$ gives $m/(2a)$ and $ma/2$, respectively. We thus obtain [4, 5]

$$\frac{\langle \hat{L}_y^{\mathrm{int}} \rangle}{\hbar} = \frac{m}{2}\left(\gamma\chi + \frac{1}{\gamma\chi}\right), \qquad m = n\ell. \tag{5}$$

Equation (5) separates discrete topological charge selection ($m = n\ell$) from continuous tuning of the mean transverse OAM through wavepacket geometry. Matched Fourier focusing inverts the scaled aspect ratio, $\chi = 1/\chi_0$, where $\chi_0 = \sigma_{x0}/(\gamma v_{\mathrm{e}}\sigma_{\tau 0})$. We vary $\chi_0$ by rescaling the transverse coordinate in both the amplitude and the vortex phase of the input sideband. The OAM magnitude reaches its minimum value $|m|\hbar$ for a circular wavepacket in the laboratory frame ($a = \gamma\chi = 1$), where the two contributions to the OAM are equal, and increases with ellipticity [Fig. 3(a)]. At 20 keV with $n = \ell = +1$, increasing $\chi$ from 1 to 2.22 raises the mean transverse OAM from $1.00\hbar$ to $1.37\hbar$ without changing the vortex charge. At fixed $n$, reversing $\ell$ changes only the sign of the OAM.

At $\chi = 1$, Eq. (5) gives an OAM per unit topological charge of $1.00\hbar$ at 20 keV and $1.11\hbar$ at 300 keV. Over the same energy range, the magnitude of vacuum dispersion $|\beta_{2,e}| \propto (\gamma v_{\mathrm{e}})^{-3}$ decreases by a factor of 83. At fixed chirp and sideband order, the matched drift length therefore increases by the same factor [Eq. (3)]. For our benchmark chirp at 20–30 keV, the first three gain sidebands require drift lengths of 0.32–1.80 m [Fig. 3(b)]. At 200 keV, even the $n = +5$ sideband requires 7.76 m of vacuum drift. Compact focusing at higher energies would therefore require a smaller chirp parameter or additional longitudinal dispersion of the appropriate sign (Supplemental Material, Note S1).

## Energy–angle and interferometric readout

Figure 4(a) outlines a diffraction-mode measurement of the joint energy–angle spectrum of the $n = +1$ sideband. A projector lens images the diffraction plane onto an angular slit that transmits $\theta_x = k_x/k_0$ while restricting $\theta_y$. A magnetic prism disperses the electrons by energy along the orthogonal detector axis. Here $\theta_x$ is measured relative to the incident beam axis and $\Delta E$ relative to the $n = +1$ sideband carrier. Without instrumental broadening, the intensity profiles along the two axes peak at $|\theta_x| = 2.66$ μrad and $|\Delta E| = 0.110$ eV. For Gaussian angular and energy resolutions of 1 μrad and 25 meV (FWHM), respectively, the central intensity is only 9% of the ring maximum. Increasing the energy spread to 0.20 eV at the same angular resolution raises this fraction to 62%. Because vacuum drift preserves spectral amplitudes, however, this ring alone identifies neither the temporal focus nor the sign of the vortex charge.

To resolve the space–time phase winding, we propose interfering the vortex wavepacket with a coherent reference derived from the same incident electron wave [Fig. 4(b)]. A chirped spatiotemporal optical vortex prepares the signal wavepacket $\psi_n$, while a phase-locked Gaussian pulse ($\ell = 0$) prepares a smooth reference $\psi_{\mathrm{ref}}$. Selecting the same PINEM sideband $n$ in both arms eliminates optical-frequency beating. An electron biprism superposes the two wavepackets at the common focus with matched wavefront curvatures and a small relative tilt along $x$, yielding the local interference intensity

$$I(x,\tau) = |\psi_n|^2 + |\psi_{\mathrm{ref}}|^2 + 2\,\mathrm{Re}(\psi_n \psi_{\mathrm{ref}}^*). \tag{6}$$

At the overlap plane, a weak, synchronized optical gate pulse tags electrons arriving near the gate delay $t_d$ by shifting their energy. An energy filter selects these electrons for imaging. At each delay, the gated spatial profile is proportional to $\int G(t_d - \tau) I(x, \tau)\, d\tau$, where $G$ is the temporal response of the gate. A gate-off image provides the background. Scanning $t_d$ maps out the space–time interferogram. Related experiments have demonstrated Ramsey-type phase control of free electrons [14] and quantum state reconstruction of attosecond electron pulse trains [15].

At 20 keV, relative beam tilts of 14.8 and 20.4 μrad produce fringe periods of 0.58 and 0.42 μm for $n = +1$ and $+2$, respectively. With spatial and temporal resolutions of 0.10 μm and 3 fs (FWHM), the simulated interferograms exhibit clear forks with one and two excess fringes [Fig. 4(b1,b2)]. We propose scanning $t_d$ in 1-fs steps, with four exposures at each delay. Stepping the reference laser phase by $\pi/(2n)$ advances the reference electron phase by $\pi/2$ per step. The four exposures recover the complex cross term averaged over the spatial and temporal responses. Its phase winds by $2\pi m$ along a closed contour enclosing the vortex core, revealing both the magnitude and sign of $m$ (Supplemental Material, Note S5). At fixed $n$ and reference tilt, reversing $\ell$ reverses both the fork orientation and the phase winding.

The antisymmetric magnetic doublet cancels the net Larmor rotation, preserving the orientation of the $x$–$\tau$ vortex plane. Under our benchmark conditions, both third-order vacuum dispersion and adjacent-sideband leakage remain negligible (Supplemental Material, Note S5).

## Discussion and outlook

A grating-based $4f$ pulse shaper maps transverse wave number and optical frequency detuning onto orthogonal axes of a spatial light modulator. For a unit-charge vortex mask, stretching the Gaussian input pulse from 10 to 50 fs shifts the relative phase between the spatial and temporal components at the film, distorting the ring into two diagonal lobes. Applying a $-78.5°$ phase offset to the mask term proportional to frequency detuning restores the 90° phase difference and the symmetric ring while preserving the chirp required for electron compression (Supplemental Material, Note S2 and Fig. S2).

At the 3.72-μrad convergence half-angle of Fig. 2(c), spherical aberration is negligible. The ring has a spatial radius of 0.52 μm, suitable for probing mesoscopic plasmonic or magnetic structures. At the larger convergence angles required for a nanometer-scale probe, the quartic aberration phase $\Phi_s \propto C_s\theta^4$ acts only on spatial frequencies and breaks space–time symmetry. In our high-aperture model, it splits the $m = +2$ vortex core into two $m = +1$ cores even at the common focus (Supplemental Material, Note S5 and Fig. S4). With the PINEM film in a plane conjugate to the objective pupil, adding $-\Phi_s/n$ to the optical near-field phase would cancel $\Phi_s$ in the $n$th sideband [16]. Achieving a nanometer-scale probe would also require controlling chromatic defocus and relaying the temporal focus to the objective image plane.

Each step of our proposed readout builds on established techniques in energy–angle mapping [17], pulsed off-axis electron holography [18], and photon gating [19]. A key practical challenge for the 3-fs interferometric readout in Fig. 4(b) is arrival-time jitter from the incoherent energy spread of the electron source. At 20 keV, an uncorrelated 0.20-eV (FWHM) spread in incident carrier energies produces arrival-time jitter of 56 fs for $n = +1$ and 28 fs for $n = +2$, blurring the fork pattern in multishot measurements. Limiting this contribution to approximately 3 fs (FWHM) requires incident carrier-energy spreads of $\lesssim 10$ and $\lesssim 20$ meV, respectively. Shorter matched drift distances relax this constraint. Here it is essential to distinguish the incoherent energy spread of the incident beam from the coherent bandwidth of each electron wavepacket. The former can be reduced by monochromation upstream of the preparation film, whereas the latter must be preserved downstream for temporal compression (Supplemental Material, Note S5).

We consider two routes to extend matched space–time lensing to a 200-keV transmission electron microscope. With vacuum dispersion alone, stretching a 5-fs pulse to 25 fs ($\phi_{\mathrm{TL}} = 46.0\ \mathrm{fs}^2$) reduces the matched drift length for the $n = +5$ sideband from 7.76 m [Fig. 3(b)] to 1.94 m. This approach requires sufficient population of the fifth sideband. Alternatively, for the first gain sideband ($n = +1$) at the benchmark chirp, focusing within a 2-m column would require a dispersive magnetic section capable of providing substantial negative group-delay dispersion while preserving transverse imaging (Supplemental Material, Note S1).

At normal incidence, conventional electron vortex beams carry OAM perpendicular to the sample surface [2], whereas a focused spatiotemporal vortex carries in-plane OAM $L_y$. Changing the optical charge from $+\ell$ to $-\ell$ at fixed sideband order $n$ reverses $L_y$ but leaves the beam energy, spot size, and focal plane unchanged. Comparing momentum-resolved energy-loss spectra for opposite signs of $L_y$ could provide a normal-incidence analogue of electron magnetic circular dichroism [20, 21], offering a route to probe transverse magnetic dipoles, surface magnons, and in-plane chiral polaritons. Beyond spectroscopy, one could investigate whether such preformed quantum wavepackets [22] transfer transverse OAM to Smith–Purcell or transition radiation.

In conclusion, we have shown how to generate a free-electron spatiotemporal vortex via PINEM and focus it in both space and time at the sample. The key is to match the magnetic focal length to the temporal focal distance of the chirped sideband in vacuum. Optical charge and sideband selection fix its discrete winding $m = n\ell$, while wavepacket aspect ratio and beam energy continuously tune its intrinsic transverse OAM. Our simulations show that time-gated off-axis electron holography reveals this space–time winding through forked interference fringes. Together, these elements bring space–time wavepacket topology into ultrafast electron optics, enabling the generation, focusing, and characterization of free-electron spatiotemporal vortices.

## Acknowledgments

Y.P. was supported by the National Natural Science Foundation of China (Grant No. 2023X0201-417-03) and start-up funding from ShanghaiTech University. K. W. is supported by the National Natural Science Foundation of China (NSFC, Grant No. 12374321) and the Talent Plan of Shanghai Branch, Chinese Academy of Sciences.

[†]Address correspondence and requests for materials to Y. P. (yiming.pan@shanghaitech.edu.cn) and K. W. (kpwang@siom.ac.cn).

## Data availability

The accompanying Mathematica archive contains the wavepacket propagation code and the multi-sideband calculations in Table S1 of the Supplemental Material.

We will make the repository public at or after publication.

### Conflicts of Interest

The authors declare no competing interests.

### AI Use Disclosure

We used Google Gemini and OpenAI Codex to assist with analytical checks, numerical programming, scientific data visualization, manuscript preparation, and the development of the interactive demonstration. We specified the physical model and parameters, checked numerical results against analytical predictions, and reviewed the manuscript and figures.

## References

[1] M. Uchida and A. Tonomura, Generation of electron beams carrying orbital angular momentum, *Nature* **464**, 737–739 (2010).

[2] J. Verbeeck, H. Tian, and P. Schattschneider, Production and application of electron vortex beams, *Nature* **467**, 301–304 (2010).

[3] G. M. Vanacore *et al.*, Ultrafast generation and control of an electron vortex beam via chiral plasmonic near fields, *Nat. Mater.* **18**, 573–579 (2019).

[4] K. Y. Bliokh and F. Nori, Spatiotemporal vortex beams and angular momentum, *Phys. Rev. A* **86**, 033824 (2012).

[5] K. Y. Bliokh, Orbital angular momentum of optical, acoustic, and quantum-mechanical spatiotemporal vortex pulses, *Phys. Rev. A* **107**, L031501 (2023).

[6] N. Jhajj, I. Larkin, E. W. Rosenthal, S. Zahedpour, J. K. Wahlstrand, and H. M. Milchberg, Spatiotemporal optical vortices, *Phys. Rev. X* **6**, 031037 (2016).

[7] A. Chong, C. Wan, J. Chen, and Q. Zhan, Generation of spatiotemporal optical vortices with controllable transverse orbital angular momentum, *Nat. Photonics* **14**, 350–354 (2020).

[8] B. Barwick, D. J. Flannigan, and A. H. Zewail, Photon-induced near-field electron microscopy, *Nature* **462**, 902–906 (2009).

[9] A. Feist *et al.*, Quantum coherent optical phase modulation in an ultrafast transmission electron microscope, *Nature* **521**, 200–203 (2015).

[10] Y. Fang, J. Kuttruff, and P. Baum, Electron matter waves with internal torque, *Nat. Phys.* **22**, 838–843 (2026).

[11] F. J. García de Abajo and C. Ropers, Spatiotemporal electron beam focusing through parallel interactions with shaped optical fields, *Phys. Rev. Lett.* **130**, 246901 (2023).

[12] N. Laštovičková Streshkova and M. Kozák, Quantum optical electron pulse shaper, *Phys. Rev. Research* **8**, 023222 (2026).

[13] See Supplemental Material for derivations of relativistic vacuum dispersion, $4f$ optical chirp compensation, matched space–time lensing, focal Hankel profiles and transverse OAM, numerical convergence and aberration-compensation tests, and multi-sideband projection from a single PINEM field.

[14] K. E. Echternkamp, A. Feist, S. Schäfer, and C. Ropers, Ramsey-type phase control of free-electron beams, *Nat. Phys.* **12**, 1000–1004 (2016).

[15] K. E. Priebe *et al.*, Attosecond electron pulse trains and quantum state reconstruction in ultrafast transmission electron microscopy, *Nat. Photonics* **11**, 793–797 (2017).

[16] A. Konečná and F. J. García de Abajo, Electron beam aberration correction using optical near fields, *Phys. Rev. Lett.* **125**, 030801 (2020).

[17] A. Feist, S. V. Yalunin, S. Schäfer, and C. Ropers, High-purity free-electron momentum states prepared by three-dimensional optical phase modulation, *Phys. Rev. Research* **2**, 043227 (2020).

[18] F. Houdellier, G. M. Caruso, S. Weber, M. J. Hÿtch, C. Gatel, and A. Arbouet, Optimization of off-axis electron holography performed with femtosecond electron pulses, *Ultramicroscopy* **202**, 26–32 (2019).

[19] M. T. Hassan, H. Liu, J. S. Baskin, and A. H. Zewail, Photon gating in four-dimensional ultrafast electron microscopy, *Proc. Natl. Acad. Sci. U.S.A.* **112**, 12944–12949 (2015).

[20] P. Schattschneider *et al.*, Detection of magnetic circular dichroism using a transmission electron microscope, *Nature* **441**, 486–488 (2006).

[21] A. Asenjo-Garcia and F. J. García de Abajo, Dichroism in the interaction between vortex electron beams, plasmons, and molecules, *Phys. Rev. Lett.* **113**, 066102 (2014).

[22] Y. Pan and A. Gover, Spontaneous and stimulated emissions of a preformed quantum free-electron wave function, *Phys. Rev. A* **99**, 052107 (2019).

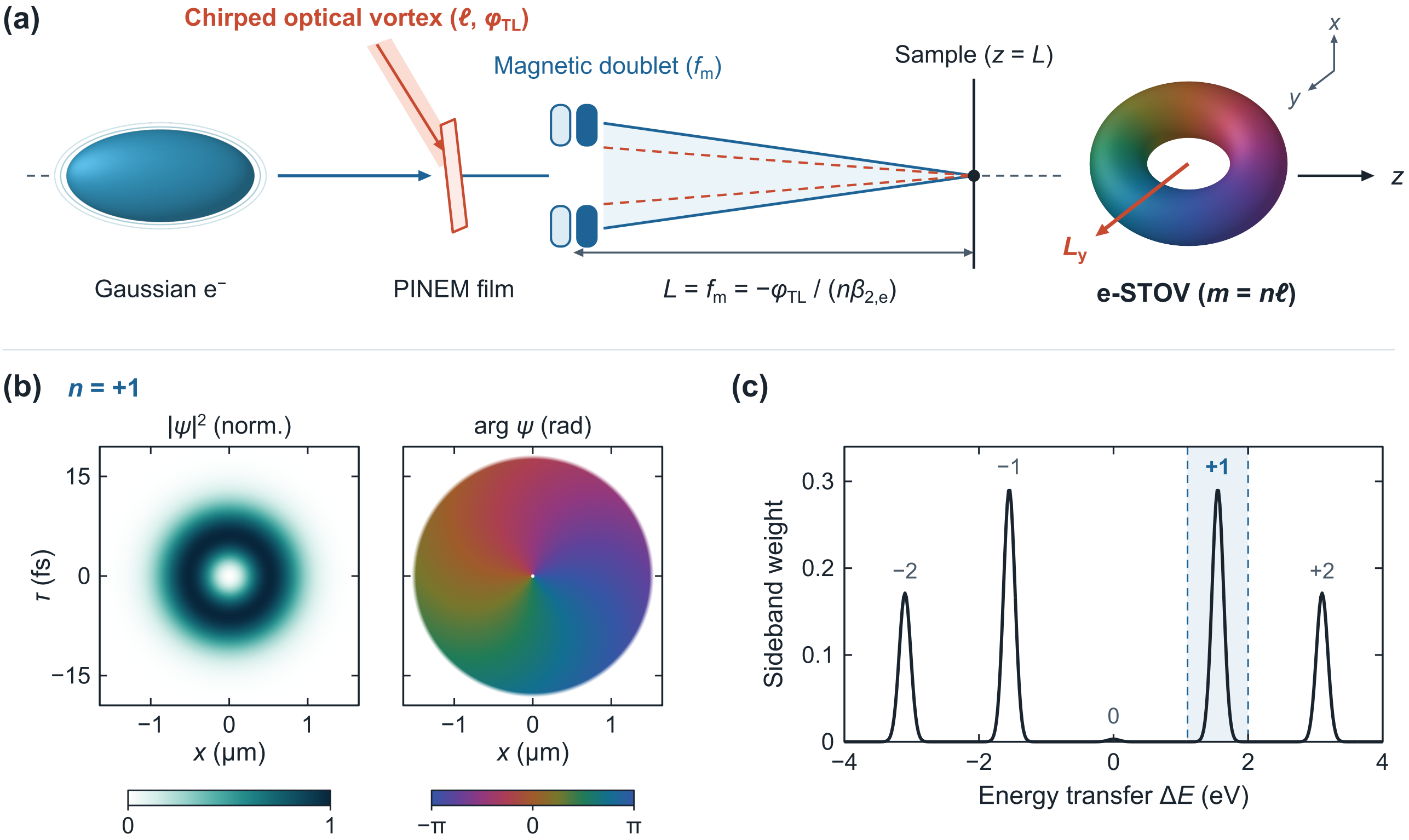

**Figure 1.** Matched space–time lensing at 20 keV. **(a)** A chirped spatiotemporal optical vortex of charge $\ell$ drives PINEM at an electron-transparent film ($z = 0$), imprinting both a vortex phase and a quadratic temporal phase on the electron wavepacket. A magnetic doublet focuses the wavepacket in space (solid blue lines), while vacuum dispersion compresses it in time (dashed red lines). The two foci coincide at the sample ($z = L$), yielding a focused electron spatiotemporal vortex (e-STOV) of charge $m = n\ell$ with transverse OAM $L_y$. **(b)** Normalized intensity $|\psi|^2$ and phase arg $\psi$ of the focused $n = +1$ Laguerre–Gaussian benchmark at $L = 0.966$ m, showing a $2\pi$ phase winding around the dark core. **(c)** Illustrative PINEM energy spectrum for local coupling $|g| = 1.15$ and a linewidth of 0.20 eV (FWHM). The shaded window selects the $n = +1$ sideband at $\Delta E = +1.55$ eV.

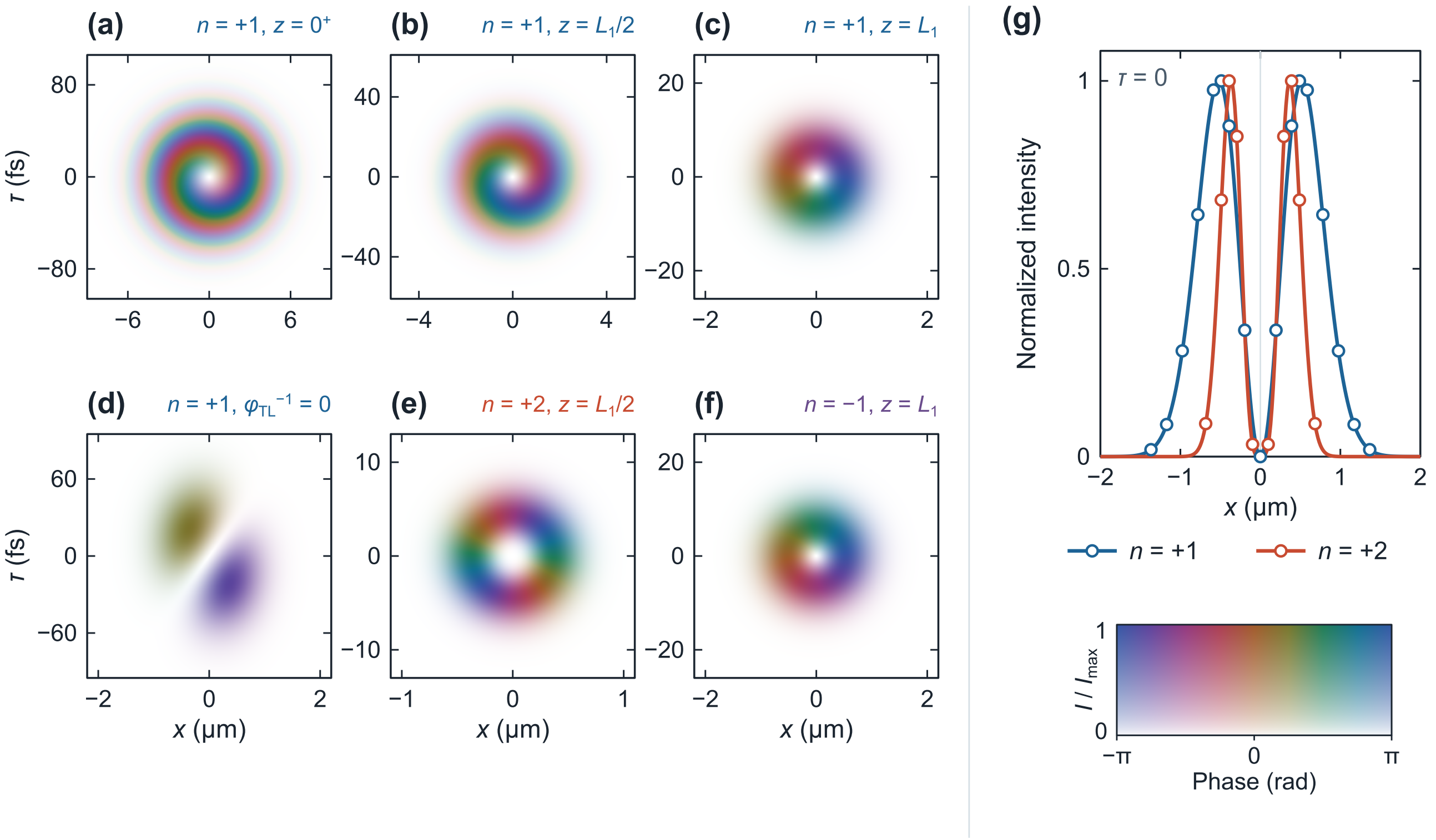

**Figure 2.** Spatiotemporal propagation and focusing of prescribed Laguerre–Gaussian sidebands at 20 keV. In **(a–f)**, hue encodes phase and color saturation scales as $(I/I_{\max})^{0.65}$, with each panel normalized to its own peak intensity. Note the different axis scales. **(a–c)** Evolution of the $n = +1$ sideband immediately after the film ($z = 0^+$), halfway through the drift ($z = L_1/2$), and at the common focus ($z = L_1 = 0.966$ m). **(d)** Spatial focus at $z = L_1$ with the time lens off ($\phi_{\mathrm{TL}}^{-1} = 0$), showing two lobes separated by a tilted intensity trough. **(e)** Focused $n = +2$ sideband at $z = f_m = L_1/2 = 0.483$ m ($4\pi$ winding). **(f)** Focused $n = -1$ loss sideband at $z = L_1$ under reversed optical chirp ($-2\pi$ winding). **(g)** Peak-normalized focal intensity profiles at $\tau = 0$ from Eq. (4) (solid curves) and numerical Fourier propagation (open circles).

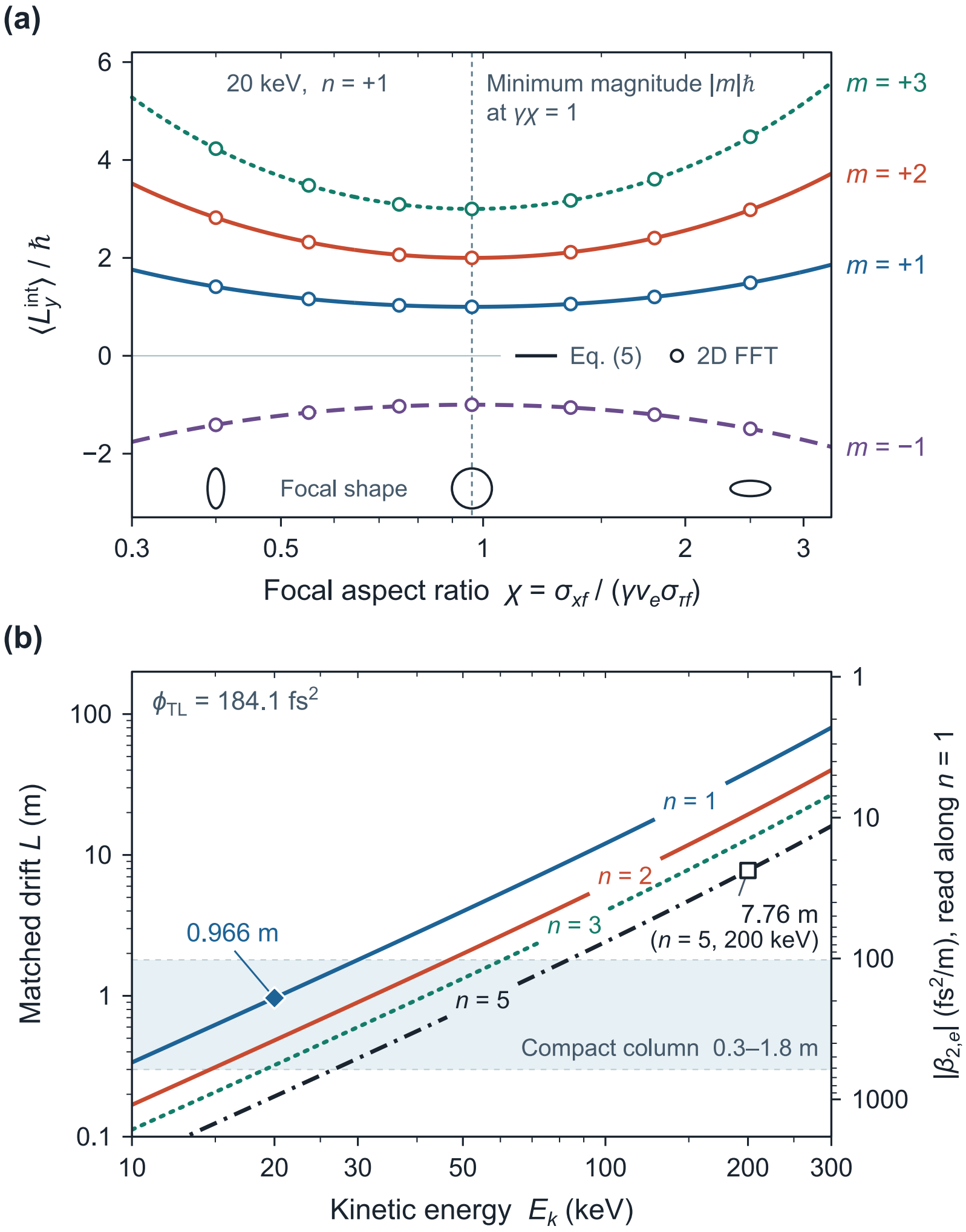

**Figure 3.** Intrinsic transverse OAM and matched drift length. **(a)** Mean intrinsic transverse OAM $\langle \hat{L}_y^{\text{int}} \rangle / \hbar$ versus scaled focal aspect ratio $\chi$ at 20 keV for $n = +1$ and $m = \ell$. Curves show Eq. (5) and open circles show two-dimensional fast Fourier transform (FFT) results. The outlines illustrate the focal shapes in the laboratory frame. The dashed vertical line marks the circular case ($\gamma\chi = 1$), where the OAM magnitude is smallest. **(b)** Matched vacuum drift length $L$ versus electron kinetic energy $E_k$ for $\phi_{\text{TL}} = 184.1 \text{ fs}^2$ and $n = 1, 2, 3,$ and $5$. The right axis gives $|\beta_{2,e}|$ along the $n = 1$ curve. Shading marks the 0.3–1.8 m range. The diamond and square mark 0.966 m (20 keV, $n = 1$) and 7.76 m (200 keV, $n = 5$), respectively.

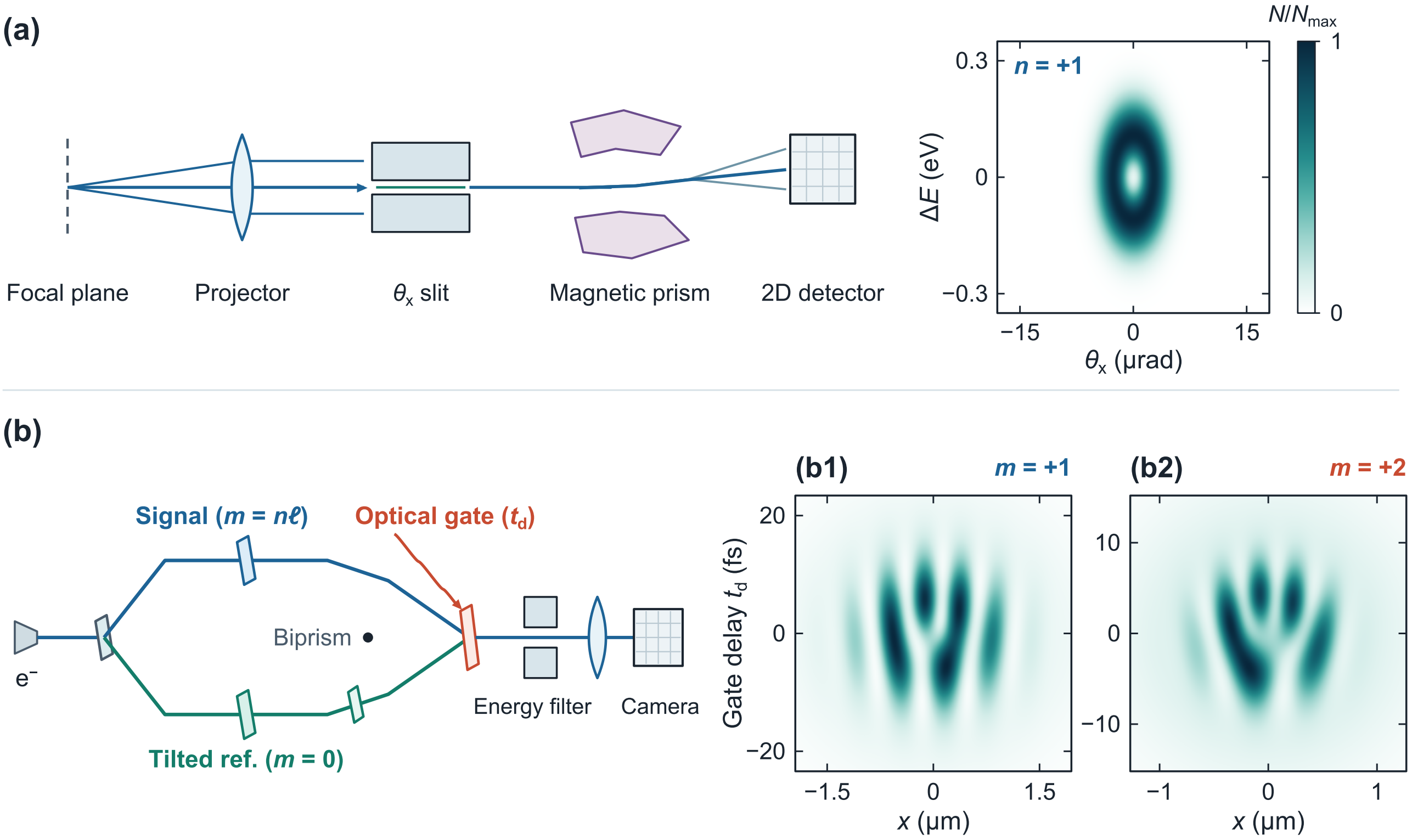

**Figure 4.** Proposed energy–angle and interferometric readouts at 20 keV. **(a)** In diffraction mode, an angular slit transmits $\theta_x$ while restricting $\theta_y$, and a magnetic prism disperses electrons by energy along the orthogonal detector axis. The simulated $n = +1$ spectrum is referenced to the sideband carrier ($\Delta E = 0$) and includes angular and energy resolutions of 1 μrad and 25 meV, respectively. **(b)** In imaging mode, an electron biprism superposes the vortex wavepacket ($m = n\ell$) and a tilted, phase-locked reference ($m = 0$) in the same PINEM sideband. Scanning the optical gate delay $t_d$ and imaging the energy-filtered electrons yields the space–time interferogram. **(b1,b2)** Simulated interferograms at zero reference phase offset ($\delta = 0$) show one and two excess fringes for $m = +1$ ($L = 0.966$ m, fringe period 0.58 μm) and $m = +2$ ($L = 0.483$ m, fringe period 0.42 μm), respectively. The spatial and temporal resolutions are 0.10 μm and 3 fs. All resolutions are Gaussian FWHM values, and each map is normalized to its own peak.

**Supplemental Material for**

# Ultrafast Free-Electron Spatiotemporal Vortices via Matched Space–Time Lensing

Yiming Pan[1†], Zirui Zhao[1], Danni Chen[1], Ruizhe Wang[2], Kangpeng Wang[2†], Zhu-Jun Wang[1].

[1] State Key Laboratory of Quantum Functional Materials, Center for Transformative Science and School of Physical Science and Technology, ShanghaiTech University, Shanghai 200031, China

[2] Department of Advanced Optical and Microelectronic Equipment, Shanghai Institute of Optics and Fine Mechanics, Chinese Academy of Sciences, Shanghai, China

[†] Correspondence to Y. P. (yiming.pan@shanghaitech.edu.cn) and K. W. (kpwang@siom.ac.cn).

- Notes S1–S3 describe relativistic electron propagation in vacuum, $4f$ optical pulse shaping and electron sideband selection, and matched space–time focusing (Figs. S1–S3).

- Note S4 derives the focal radial profile and intrinsic transverse orbital angular momentum (OAM).

- Note S5 summarizes the numerical propagation method, readout models, and experimental tolerances. It also examines spherical aberration at large apertures and its ideal optical compensation (Fig. S4) and compares two electron sidebands projected from a single optical near field (Table S1).

# Note S1. Relativistic propagation in vacuum

Consider a free electron traveling along $+z$ with mean speed $v_e$. Both spin states obey the same relativistic dispersion relation $E^2 = (\hbar ck)^2 + m_e^2c^4$, where $k = |\mathbf{k}|$. The carrier energy and momentum are $E_0 = \gamma m_e c^2$ and $p_0 = \hbar k_0 = \gamma m_e v_e$, respectively. Writing the total energy as $E = E_0 + \hbar\Omega$, we subtract the dispersion relation at $\Omega = 0$ to obtain

$$k^2(\Omega) = k_0^2 + \frac{2E_0}{\hbar c^2}\Omega + \frac{\Omega^2}{c^2} \tag{S1}$$

We define the dispersion coefficients at the carrier by $\beta_{j,e} = d^jk/d\Omega^j\big|_{\Omega=0}$. Differentiating Eq. (S1) once gives the inverse group speed $\beta_{1,\mathrm{e}} = 1/v_\mathrm{e}$. The second and third derivatives at $\Omega = 0$ yield $\beta_{1,e}^2 + k_0\beta_{2,e} = 1/c^2$ and $k_0\beta_{3,\mathrm{e}} = -3\beta_{1,\mathrm{e}}\beta_{2,\mathrm{e}}$, respectively. Using $k_0 = \gamma m_e v_e/\hbar$, we obtain

$$\beta_{2,e} = -\frac{1}{k_0\gamma^2v_e^2} = -\frac{\hbar}{\gamma^3m_ev_e^3}, \qquad \beta_{3,e} = \frac{3\hbar^2}{\gamma^4m_e^2v_e^5}. \tag{S2}$$

For a paraxial, narrowband wavepacket with transverse wave number $k_\perp = (k_x^2 + k_y^2)^{1/2} \ll k_0$ and $|\hbar\Omega| \ll E_\mathrm{k}$ [where $E_\mathrm{k} = (\gamma - 1)m_\mathrm{e}c^2$ is the kinetic energy], we expand $k_z = [k^2(\Omega) - k_\perp^2]^{1/2} \simeq k(\Omega) - k_\perp^2/[2k(\Omega)]$. Factoring out the carrier phase and switching to the co-moving arrival time $\tau = t - z/v_\mathrm{e}$ removes $k_0 + \Omega/v_\mathrm{e}$. Counting $k_\perp/k_0$ and $\Omega/(k_0v_e)$ as first-order quantities, we retain all terms through third order to obtain

$$k_z - k_0 - \frac{\Omega}{v_e} \simeq -\frac{k_\perp^2}{2k_0} + \frac{\beta_{2,e}\Omega^2}{2} + \frac{\beta_{3,e}\Omega^3}{6} + \frac{\Omega k_\perp^2}{2k_0^2v_e}. \tag{S3}$$

Here the final mixed term describes weak spatio-chromatic coupling due to the energy dependence of the diffraction coefficient $1/[2k(\Omega)]$. Under the Fourier convention $\exp[i(k_xx + k_yy - \Omega\tau)]$, $\beta_{2,\mathrm{e}} < 0$ gives the two leading quadratic terms the same sign. We now retain only these two terms. Because $k_0|\beta_{2,\mathrm{e}}|(\gamma v_\mathrm{e})^2 = 1$, rescaling the arrival time as $\xi_\parallel = \gamma v_\mathrm{e}\tau$ makes the propagation operator isotropic in $(x, y, \xi_\parallel)$. The envelope then obeys

$$\partial_z\psi = \frac{i}{2k_0}(\partial_x^2 + \partial_y^2)\psi + \frac{i|\beta_{2,e}|}{2}\partial_\tau^2\psi = \frac{i}{2k_0}(\partial_x^2 + \partial_y^2 + \partial_{\xi_\parallel}^2)\psi. \tag{S4}$$

Thus a freely drifting wavepacket spreads by the same law along all three scaled coordinates $(x, y, \xi_\parallel)$, a symmetry we exploit in Note S3 to match the spatial and temporal Fourier planes. Physically, the factor $\gamma$ in $\xi_\parallel$ reflects the anisotropy of relativistic inertia. At the carrier momentum, the curvature of the energy–momentum relation is $1/(\gamma m_\mathrm{e})$ in either transverse direction and $1/(\gamma^3m_\mathrm{e})$ along the beam. For a given energy modulation, faster electrons therefore acquire a smaller velocity spread and require a longer drift to compress in time. Consequently, $|\beta_{2,e}| = \hbar/(\gamma^3m_ev_e^3)$ falls rapidly with beam energy, and the vacuum focal distance at fixed chirp and sideband order [Eq. (3) of the main text] grows as $(\gamma v_\mathrm{e})^3$. At 200 keV, our $\phi_\mathrm{TL} = 184.1\ \mathrm{fs}^2$ benchmark requires 38.8 m of vacuum drift for $n = +1$, or 7.76 m for $n = +5$.

## Fresnel propagation and added magnetic dispersion

Over a vacuum drift of length $L$, let $\lambda_{\mathrm{e}} = 2\pi/k_0$ denote the de Broglie wavelength and $D_t = |\beta_{2,\mathrm{e}}|L$ the magnitude of the accumulated group-delay dispersion. The Green's function of Eq. (S4) separates into a spatial Fresnel kernel $K_\perp$ and a temporal Fresnel kernel $K_t$. With $\Delta x = x - x'$, $\Delta y = y - y'$, and $\Delta\tau = \tau - \tau'$, these kernels take the form

$$K_\perp = \frac{1}{i\lambda_e L} \exp\left[\frac{ik_0}{2L}\left(\Delta x^2 + \Delta y^2\right)\right], \qquad K_t = \frac{\exp[i\Delta\tau^2/(2D_t)]}{\sqrt{2\pi i D_t}}. \tag{S5}$$

The wavepacket after propagation over a distance $L$ is then given by

$$\psi(x, y, \tau; L) = \iiint K_\perp K_t\, \psi(x', y', \tau'; 0)\, \mathrm{d}x'\, \mathrm{d}y'\, \mathrm{d}\tau' \tag{S6}$$

The two kernels have the same mathematical form in the scaled coordinates. This equivalence allows a magnetic lens and a time lens to cancel the respective quadratic phases in the input coordinates at a common sample plane.

Figure S1 benchmarks free drift with an unchirped 20-keV Gaussian wavepacket $\psi \propto \exp(-x^2/\sigma_{x0}^2 - \tau^2/\sigma_{\tau 0}^2)$. Evaluating Eq. (S6) gives the $1/e^2$ intensity radii $\sigma_j(z) = \sigma_{j0}[1 + (z/L_j)^2]^{1/2}$ ($j = x, \tau$), governed by the Rayleigh length $L_x = k_0\sigma_{x0}^2/2$ and dispersion length $L_\tau = \sigma_{\tau 0}^2/(2|\beta_{2,e}|)$. For a Gaussian wavepacket, each radius equals twice the corresponding RMS width. Choosing matched input scales $\sigma_{x0} = \gamma v_{\mathrm{e}}\sigma_{\tau 0}$ (3.60 μm and 42.47 fs, corresponding to a 50-fs intensity FWHM) sets $L_x = L_\tau = 4.732$ m. Because the sample distance $L_1 = 0.966$ m is only about one fifth of this common length, both radii increase by just 2.1%, from 3.60 to 3.67 μm in space and from 42.47 to 43.34 fs in time. The time lens introduced in the main text establishes a correlation between electron energy and arrival time, allowing the same vacuum dispersion to compress the wavepacket over this short distance.

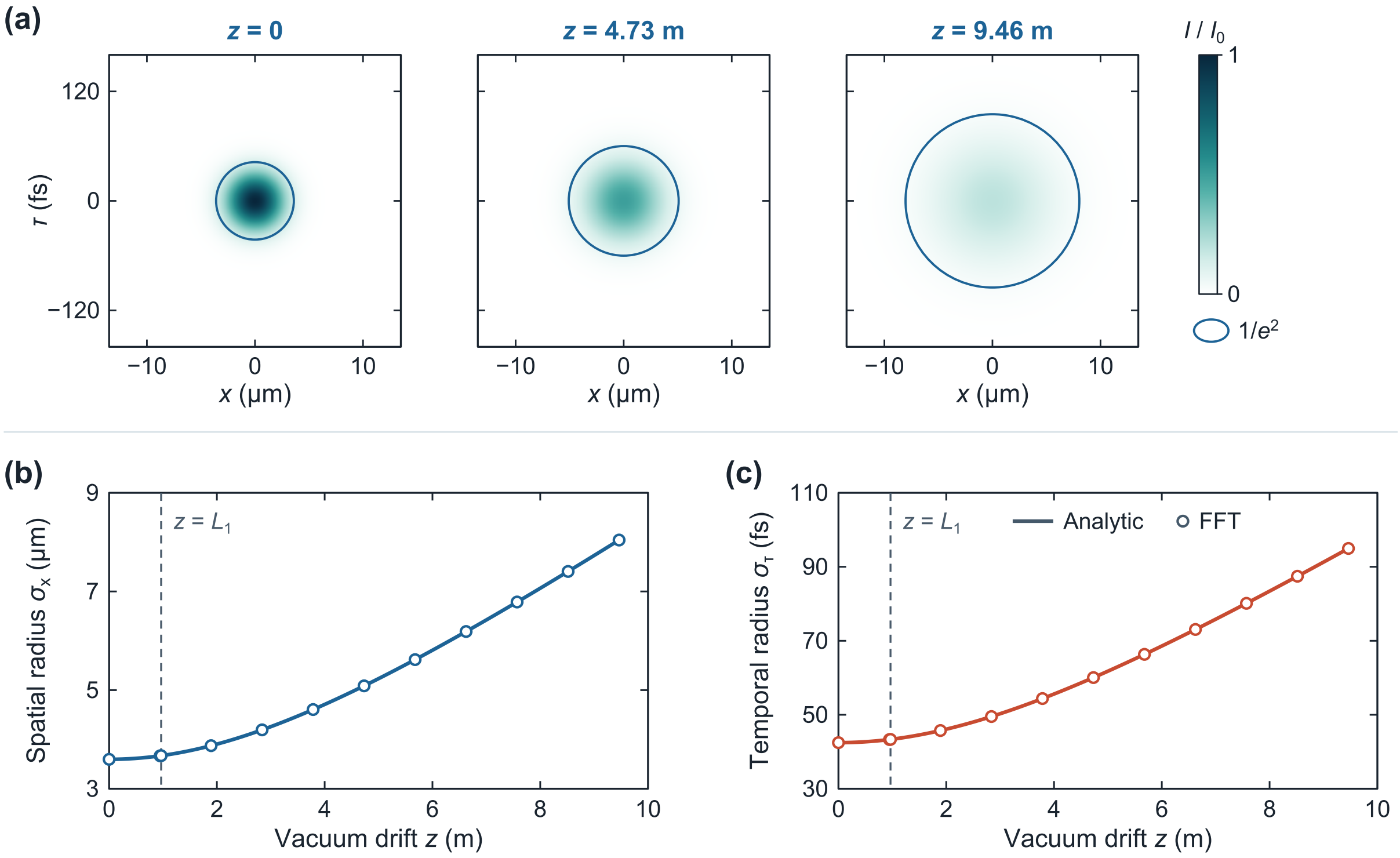

**Figure S1.** Free relativistic drift of an unchirped 20-keV Gaussian wavepacket. **(a)** $y$-integrated probability density $I/I_0$ at $z = 0$, $L_x = 4.73$ m, and $2L_x = 9.46$ m, shown on a common color scale normalized to the input peak $I_0$. The blue contour in each panel marks $1/e^2$ of the peak density at that plane. **(b,c)** Spatial ($\sigma_x$) and temporal ($\sigma_\tau$) $1/e^2$ intensity radii versus drift distance $z$. Solid curves show the analytical predictions in the quadratic approximation. Open circles show twice the RMS widths obtained from independent FFT propagation. Vertical dashed lines mark the sample plane $z = L_1 = 0.966$ m used for matched focusing of the $n = +1$ sideband in the main text.

At higher beam energies such as 200 keV ($|\beta_{2,\mathrm{e}}| \simeq 4.74$ $\mathrm{fs}^2/\mathrm{m}$), a 2-m vacuum drift supplies only 9.5 $\mathrm{fs}^2$ of dispersion. Additional dispersion can be introduced using a magnetic section. We define the relative momentum deviation as $\delta = \delta p/p_0$ and adopt the longitudinal coordinate $\zeta = z - v_\mathrm{e}t = -v_\mathrm{e}\tau$, so that positive $\zeta$ corresponds to earlier arrival. For a reference path of length $L$, the total longitudinal transport coefficient is $R_{56}^{\mathrm{tot}} = \partial\zeta/\,\partial\delta = L/\gamma^2 + R_{56}^{\mathrm{mag}}$, where $R_{56}^{\mathrm{mag}}$ accounts for the momentum dependence of the path length. When higher-energy electrons follow a shorter path ($R_{56}^{\mathrm{mag}} > 0$), they arrive earlier, enhancing the negative group-delay dispersion of free drift. Using $\delta E = v_e\delta p = \hbar\Omega$, we obtain

$$\phi_{2,e}^{\mathrm{eff}} = \beta_{2,e}L - \frac{\hbar}{\gamma m_e v_e^3} R_{56}^{\mathrm{mag}}. \tag{S7}$$

Matching our benchmark chirp $\phi_{\mathrm{TL}} = 184.1$ $\mathrm{fs}^2$ at 200 keV and $n = +1$ over a 2-m reference path would require an additional $R_{56}^{\mathrm{mag}} \approx +19$ m while preserving stigmatic transverse imaging. This corresponds to an additional group-delay dispersion of $-174.6$ $\mathrm{fs}^2$, supplementing the $-9.5$ $\mathrm{fs}^2$ provided by the 2-m vacuum drift. This demanding requirement can be relaxed by combining a magnetic imaging filter with a smaller ratio $|\phi_{\mathrm{TL}}|/|n|$. Conversely, in pure vacuum ($R_{56}^{\mathrm{mag}} = 0$), focusing within 2 m at 200 keV requires $|\phi_{\mathrm{TL}}|/|n| \lesssim 9.5$ $\mathrm{fs}^2$. Stretching a 5-fs pulse to 25 fs ($\phi_{\mathrm{TL}} = 46.0$ $\mathrm{fs}^2$), for instance, focuses the $n = +5$ sideband at $L = 1.94$ m, provided the PINEM drive populates the fifth sideband sufficiently.

## Note S2. Optical shaping and sideband selection

The symmetric $4f$ pulse shaper in Fig. S2(a) consists of two diffraction gratings $G_1$, $G_2$ with groove period $d_{\text{g}}$ and two spherical lenses $L_1$, $L_2$ of focal length $f_{\text{opt}}$. With the grating grooves parallel to $x$, the first grating–lens pair maps the transverse optical wave number $k_x^{\text{opt}}$ and frequency detuning $\Omega_{\text{L}} = \omega - \omega_{\text{L}}$ onto the orthogonal $x_F$ and $y_F$ axes, respectively, of a two-dimensional spatial light modulator (SLM). The second lens–grating pair recombines the modulated components to form the output field in $(x, \tau)$. At fixed incidence angle $\theta_{\text{i}}$, differentiating the first-order grating law $d_{\text{g}}(\sin\theta_{\text{i}} + \sin\theta_{\text{d}}) = 2\pi c/\omega$ at the carrier frequency $\omega_L$ gives $\delta\theta_d = -[\lambda_L^2/(2\pi c\, d_g \cos\theta_d)]\Omega_L$, where $\theta_d$ is the diffraction angle at $\omega_{\text{L}}$. Orienting $+y_F$ toward higher frequencies ($y_F = -f_{\text{opt}}\delta\theta_{\text{d}}$) yields the linearized Fourier-plane mapping

$$x_F = \frac{f_{\text{opt}}}{k_L} k_x^{\text{opt}}, \qquad y_F = \alpha_g \Omega_L, \qquad \alpha_g = \frac{f_{\text{opt}}\lambda_L^2}{2\pi c\, d_g \cos\theta_d} > 0. \tag{S8}$$

At $\lambda_{\text{L}} = 800$ nm ($k_{\text{L}} = 2\pi/\lambda_{\text{L}}$), a 1200 lines/mm grating at $\theta_{\text{d}} = 30°$ paired with an $f_{\text{opt}} = 100$ mm lens gives $\alpha_{\text{g}} = 4.71 \times 10^{-17}$ m s. A transform-limited 10-fs (intensity FWHM) Gaussian pulse has a spectral intensity FWHM of $2.77 \times 10^{14}$ rad/s, corresponding to a spatial span of approximately 13.05 mm along $y_F$ under the linearized mapping. This mapping allows a two-dimensional mask to control the spatial and temporal structure of the optical pulse jointly.

For a Gaussian field $\exp(-\tau^2/\sigma^2)$, the intensity FWHM equals $(2\ln 2)^{1/2}\sigma$. Let $\sigma_{t\text{L}}$ and $\sigma_{\tau 0}$ denote the $1/e$ half-widths of the field amplitude before and after stretching. For positive group-delay dispersion $\phi_{\text{opt}}$, the pulse shaper multiplies the transform-limited input spectrum $\exp(-\sigma_{tL}^2\Omega_L^2/4)$ by the phase factor $\exp(+i\phi_{\text{opt}}\Omega_L^2/2)$. The inverse Fourier transform with kernel $e^{-i\Omega_L\tau}$ yields a stretched temporal envelope proportional to $\exp[-\tau^2/\sigma_{\tau 0}^2 - i\tau^2/(2\phi_{\text{TL}})]$, where

$$\phi_{\text{opt}} = \frac{\sigma_{tL}}{2}\sqrt{\sigma_{\tau 0}^2 - \sigma_{tL}^2}, \qquad \phi_{\text{TL}} = \phi_{\text{opt}}\left[1 + \left(\frac{\sigma_{tL}^2}{2\phi_{\text{opt}}}\right)^2\right]. \tag{S9}$$

Stretching the Gaussian envelope of an 800-nm pulse fivefold from 10 to 50 fs in intensity FWHM ($\sigma_{t\text{L}} = 8.49$ fs to $\sigma_{\tau 0} = 42.47$ fs) requires a group-delay dispersion of $\phi_{\text{opt}} = 176.7$ $\text{fs}^2$ and produces the time-lens chirp parameter $\phi_{\text{TL}} = 184.1$ $\text{fs}^2$. For this fivefold stretch, $\phi_{\text{TL}} = (25/24)\phi_{\text{opt}}$, with the difference arising from the finite duration of the input pulse.

## Compensating the vortex mask for optical chirp

Stretching the pulse inside the $4f$ shaper alters the relative phase at the film between the two field components generated by the vortex mask. This can distort the vortex intensity profile even when the desired temporal chirp is achieved. Consider a separable Gaussian input and write $k = k_x^{\mathrm{opt}}$ for the transverse optical wave number. We use the inverse-transform kernel $\exp[i(kx - \Omega_{\mathrm{L}}\tau)]$. With the positive quadratic spectral phase $+\phi_{\mathrm{opt}}\Omega_L^2/2$ applied, but before introducing the vortex mask, the spectrum $\tilde{G}(k, \Omega_L)$ and its space–time envelope $G(x, \tau) = \mathcal{F}^{-1}[\tilde{G}]$ read

$$\tilde{G} \propto e^{-\sigma_{x0}^2 k^2/4 - A\Omega_L^2}, \qquad G \propto e^{-x^2/\sigma_{x0}^2 - \tau^2/(4A)}, \qquad A = \frac{\sigma_{tL}^2}{4} - \frac{i\phi_{\mathrm{opt}}}{2}.$$

Separating the real and imaginary parts of $1/(4A)$ recovers Eq. (S9) together with the quadratic temporal phase $-\tau^2/(2\phi_{\mathrm{TL}})$. Restoring the optical carrier $e^{-i\omega_L\tau}$ gives an instantaneous frequency $\omega_{\mathrm{L}} + \tau/\phi_{\mathrm{TL}}$, so lower (red) frequencies arrive ahead of higher (blue) frequencies. Writing $2A$ in polar form, with $\tan\theta_{\mathrm{c}} = [(\sigma_{\tau 0}/\sigma_{t\mathrm{L}})^2 - 1]^{1/2}$, gives

$$2A = \frac{\sigma_{tL}\sigma_{\tau 0}}{2} e^{-i\theta_c}, \qquad \tan\theta_c = \frac{2\phi_{\mathrm{opt}}}{\sigma_{tL}^2}.$$

Let $u = x/\sigma_{x0}$ and $v = \tau/\sigma_{\tau 0}$ denote normalized film coordinates (with $+\tau$ pointing upward), and let $\ell = \pm 1$ be the target winding in the $(u, v)$ plane. Multiplying $\tilde{G}$ by $k$ applies $-i\partial_x$ to $G$, whereas multiplying $\tilde{G}$ by $\Omega_L$ applies $+i\partial_\tau$. Consequently, the spatial and spectral terms $(\sigma_{x0}/2)k\tilde{G}$ and $(\sigma_{tL}/2)\Omega_L\tilde{G}$ transform to $iuG$ and $-ie^{i\theta_c}vG$, respectively. The temporal component thus acquires an additional phase $+\theta_c$ relative to the spatial component.

Without phase precompensation, the vortex mask $(\sigma_{x0}/2)k - i\ell(\sigma_{t\mathrm{L}}/2)\Omega_{\mathrm{L}}$ transforms the Gaussian spectrum into $i(u + i\ell e^{i\theta_c}v)G$. The resulting intensity contains a cross term, $|u + i\ell e^{i\theta_c}v|^2 = u^2 + v^2 - 2\ell\sin\theta_c\, uv$, which breaks the circular symmetry in the $(u, v)$ plane. Shifting the phase of the frequency-linear mask term by $\Delta\theta = -\theta_{\mathrm{c}}$ cancels this chirp-induced phase shift and restores the $90°$ phase difference between the two components at the film,

$$P_\ell = \frac{\sigma_{x0}}{2}k - i\ell\, e^{-i\theta_c}\frac{\sigma_{tL}}{2}\Omega_L, \qquad \mathcal{F}^{-1}[P_\ell\tilde{G}] = i(u + i\ell v)G.$$

For our fivefold stretch, $\theta_c = \arctan\sqrt{24} = 78.46^\circ$, giving a precompensation angle of $\Delta\theta = -78.46°$. Figure S2 compares both cases for $\ell = +1$. Without precompensation ($\Delta\theta = 0$), the intensity ratio along the two diagonals in the normalized $(u, v)$ plane, $I(u, u)/I(u, -u)$ for $u > 0$, drops to $(1 - \sin\theta_{\mathrm{c}})/(1 + \sin\theta_{\mathrm{c}}) = 0.0102$ [Fig. S2(b,c)]. Applying $\Delta\theta = -78.46°$ restores a circular intensity profile at the film, with $I(u, u)/I(u, -u) = 1$ [Fig. S2(d,e)]. Both fields retain a winding number of $+1$. The precompensation preserves the quadratic temporal phase required for electron focusing.

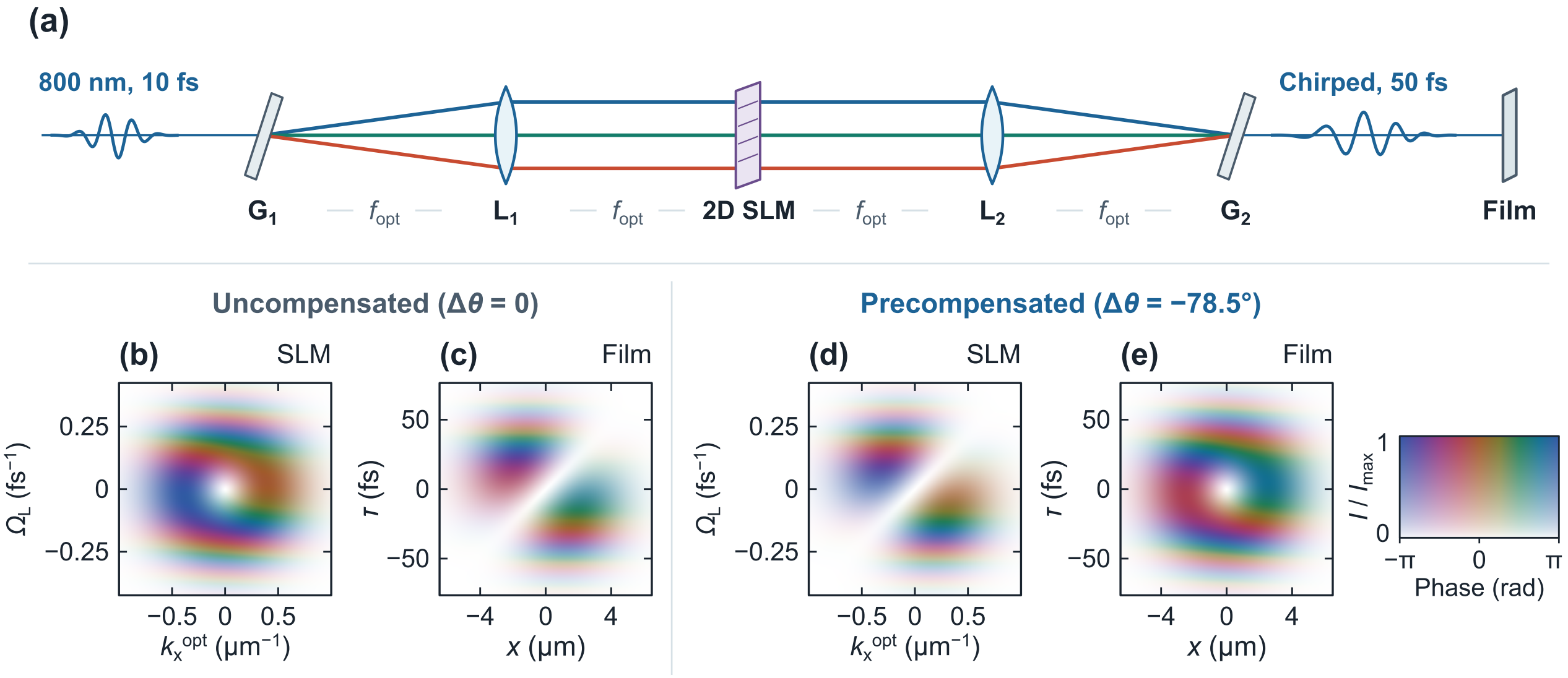

**Figure S2.** Formation of a chirped spatiotemporal optical vortex in a 4*f* pulse shaper. **(a)** The first grating–lens pair ($G_1$, $L_1$) maps the transverse wave number $k_x^{\text{opt}}$ and frequency detuning $\Omega_L$ onto orthogonal axes of the 2D SLM. The SLM applies the vortex mask and a group-delay dispersion of $\phi_{\text{opt}} = 176.7$ $fs^2$, stretching the Gaussian envelope of the 800-nm pulse from 10 to 50 fs (intensity FWHM). **(b,c)** Modulated spectrum at the SLM and space–time field at the film, respectively, without phase precompensation ($\Delta\theta = 0$). **(d,e)** Corresponding fields after shifting the phase of the frequency-linear mask term by $\Delta\theta = -78.46°$ ($\approx -78.5°$). Both cases assume compensated geometric delay at the film. Precompensation restores a circular intensity profile in $(u, v)$ while preserving the +1 winding and temporal chirp at the film. Hue encodes phase. The color weight is $(I/I_{\text{max}})^{0.65}$, where $I_{\text{max}}$ is the peak intensity in each panel.

A phase-only SLM can encode the complex mask $P_\ell(k, \Omega_{\text{L}})$ in a selected diffraction order by varying the local modulation depth and phase of a blazed grating. Preparing higher optical charges $|\ell| > 1$ directly in the laser field, $[u + i\,\text{sgn}(\ell)v]^{|\ell|}G$, requires the spectral profile $[(i/\sigma_{x0})\,\partial_k + (\text{sgn}(\ell)/\sigma_{\tau 0})\,\partial_{\Omega_L}]^{|\ell|}\tilde{G}$. Repeated differentiation of the spatial and spectral Gaussian factors generates lower-order polynomial terms. For $|\ell| = 2$, the spatial and spectral derivatives contribute 1/2 and $-2A/\sigma_{\tau 0}^2$, respectively, to the constant term of the mask. These contributions cancel for an unchirped Gaussian. In the presence of chirp, retaining the residual term prevents the doubly charged vortex core from splitting at the film. Generating an $m = +2$ electron vortex in the $n = +2$ PINEM sideband (Table S1) requires only the unit-charge ($\ell = +1$) optical mask above.

## Imprinted phase and sideband amplitude

At the interaction film, after factoring out the optical carrier, including its transverse phase, we write the complex envelope of the shaped optical drive in terms of a nonnegative amplitude $A_{\text{opt}}(x, y, \tau) \geq 0$ (incorporating any vortex zero and the Gaussian envelopes in $x, y, \tau$) and phase $\Phi_g$,

$$\text{E}_{4f} \propto A_{\text{opt}}(x, y, \tau)e^{i\Phi_g}, \qquad \Phi_g = \ell\text{arg}(x + i\eta\tau) - \frac{\tau^2}{2\phi_{\text{TL}}}. \tag{S10}$$

where $\eta = \sigma_{x0}/\sigma_{\tau 0} > 0$ converts time to length ($\eta = \gamma v_{\text{e}}$ for a circular input in scaled coordinates). Coupling free electrons to light requires a longitudinal electric field component along $z$, provided here by obliquely incident *p*-polarized light on an electron-transparent membrane. At 20 keV and 800 nm, the characteristic length $v_{\text{e}}/\omega_{\text{L}} = 34.6$ nm corresponds to a transit phase of one radian. For a membrane thickness $d = 10–20$ nm, the transit phase $\omega_L d/v_e$ ranges from 0.29 to 0.58 rad.

For a membrane normal to the electron beam, let $\theta_{\text{film}}$ denote the signed angle of incidence in the $x$–$z$ plane, measured from $+z$ toward $+x$. Oblique incidence introduces a geometric arrival-time delay $\kappa_t x$ with $\kappa_t = \sin\theta_{\text{film}}/c$. At $|\theta_{\text{film}}| = 30°$, the delay magnitude is 6.0 fs from the beam center to $x = \sigma_{x0} = 3.60$ μm. This delay can be canceled by imposing the phase factor $\exp(-i\kappa_t x\Omega_{\text{L}})$ in the $(x, \Omega_{\text{L}})$ plane. Equivalently, the full target spectrum is sheared via $k \mapsto k + \kappa_t\Omega_{\text{L}}$, with $k$ conjugate to the film coordinate $x$. Pulse-front compensation leaves the transverse carrier phase unchanged. We assume that any resulting deflection of the selected electron sideband is corrected separately by electron-beam steering.

We write the real longitudinal near field as $E_z^{\text{real}}(x, y, z, t) = 2\text{Re}[\mathcal{E}_z(x, y, z, t)e^{-i\omega_L t}]$, where $\mathcal{E}_z$ is the slowly varying complex amplitude of the positive-frequency component. Along the trajectory $t = \tau + z/v_e$, an electron of charge $-e$ ($e > 0$) experiences the dimensionless PINEM coupling

$$g(x, y, \tau) = -\frac{e}{\hbar\omega_L}\int \mathcal{E}_z(x, y, z, \tau + z/v_e)\, e^{-i\omega_L z/v_e}\, dz.$$

Here $e^{-i\omega_L z/v_e}$ selects the synchronous longitudinal spatial harmonic with wave number $q_z = \omega_L/v_e$. Since $v_e < c$, this wave number exceeds the free-space optical wave number, highlighting the role of the membrane near field. As in Eq. (S10), we factor out the transverse carrier phase, whose effect on the selected sideband is compensated by the beam steering described above. We assume that the effective complex response of the membrane is approximately constant over the relevant spatial and optical bandwidths. Absorbing the remaining constant phase offset into the phase reference, we write $g = |g|e^{i\Phi_g}$.

In the non-recoil limit ($\hbar\omega_{\text{L}} \ll E_{\text{k}}$), the thin-film interaction modulates the electron phase by $2|g|\sin(\Phi_g - \omega_{\text{L}}\tau)$. Applying the Jacobi–Anger expansion yields

$$e^{ge^{-i\omega_L\tau} - g^* e^{i\omega_L\tau}} = \sum_{n=-\infty}^{\infty} J_n(2|g|)e^{in(\Phi_g - \omega_L\tau)}. \tag{S11}$$

The PINEM interaction imprints the phase $n\Phi_g$ on the $n$th sideband, producing vortex charge $m = n\ell$. Energy filtering selects this sideband at $\Delta E = n\hbar\omega_L$. Each sideband carries a local probability $J_n^2(2|g|)$, whose first maxima for $|n| = 1, 2, 3$ reach 33.9%, 23.7%, and 18.9% at $|g| \simeq 0.92$, 1.53, and 2.10, respectively. Spatial variation of $J_n(2|g|)$ shapes the radial profile and introduces a radial $\pi$ phase jump wherever $J_n$ changes sign. No such jump occurs at the film for the coupling profile in Eq. (S28), where $|g|_{\text{max}} = 1.15$. Note S4 analyzes prescribed radial envelopes, whereas Note S5 evaluates the integrated conversion yields from a single coupling field by averaging the local sideband probabilities over the incident electron density [Eq. (S29) and Table S1].

# Note S3. Matching the spatial and temporal lenses

## Magnetic focusing without net rotation

To preserve the orientation of the $x$–$\tau$ vortex plane, the magnetic lens must focus the electron wavepacket without introducing a net rotation about the beam axis.

Near the axis of an axially symmetric solenoid with on-axis field $B_z(z)$, the symmetric-gauge vector potential is $A_\phi \simeq rB_z/2$, where $r = \sqrt{x^2 + y^2}$. For an electron of charge $-e$ ($e > 0$) and reference momentum $p_0 = \gamma m_e v_e = \hbar k_0$, the relativistic paraxial Hamiltonian for transverse motion is $H_\perp = (\mathbf{p}_\perp + e\mathbf{A}_\perp)^2/(2\gamma m_e)$, where $\mathbf{p}_\perp = -i\hbar\nabla_\perp$ is the transverse canonical momentum. Expanding the square gives the scalar paraxial equation

$$i\hbar v_e \, \partial_z \psi = \left[ -\frac{\hbar^2 \nabla_\perp^2}{2\gamma m_e} + \frac{eB_z}{2\gamma m_e} \hat{L}_z + \frac{e^2 B_z^2 r^2}{8\gamma m_e} \right] \psi. \tag{S12}$$

Here, $L_z = xp_y - yp_x$ is the canonical orbital angular momentum about the beam axis. The middle term drives Larmor rotation, and the final diamagnetic term provides radial focusing.

In the Larmor frame, the term proportional to $L_z$ vanishes, leaving the radial focusing term unchanged. In the thin-lens approximation, we neglect transverse displacement within the lens and match the accumulated quadratic phase to $-k_0 r^2/(2f_{\mathrm{m}})$. The resulting Larmor angle $\theta_{\mathrm{L}}$ and thin-lens focal power $1/f_{\mathrm{m}}$ are

$$\theta_L = \frac{e}{2p_0} \int B_z \, \mathrm{d}z, \qquad \frac{1}{f_m} = \frac{e^2}{4p_0^2} \int B_z^2 \, \mathrm{d}z. \tag{S13}$$

Because $\theta_{\mathrm{L}}$ is odd in $B_z$ while $1/f_{\mathrm{m}}$ is even, two identical coils carrying equal and opposite currents cancel each other's Larmor rotation. For negligible field overlap, their focusing powers add, with a spacing correction of $-d_{\mathrm{m}}/(f_1 f_2)$ for coil separation $d_{\mathrm{m}}$. If the fields overlap, the focal power must be evaluated using the total on-axis field in Eq. (S13). For a Glaser bell field $B_z(z) = B_0/[1 + (z/a)^2]$ with $a = 5$ mm, neglecting field overlap and the spacing correction, we estimate that a focal length of $f_{\mathrm{m}} = 0.966$ m at 20 keV can be achieved with $B_0 \simeq 7.82$ mT per coil. The corresponding individual rotations of $\pm 7.31°$ cancel at the doublet exit.

## Simultaneous Fourier focusing

We model the magnetic doublet as a thin lens at the film plane. It imparts the spatial phase $-k_0(x'^2 + y'^2)/(2f_m)$, while the selected $n$th sideband carries the temporal phase $-n\tau'^2/(2\phi_{\mathrm{TL}})$ imprinted by the PINEM interaction. Vacuum drift over a distance $L$ introduces the Fresnel phases in Eq. (S5). The terms quadratic in the input coordinates $(x', y', \tau')$ cancel the corresponding lens phases simultaneously at a common Fourier plane when

$$L = f_m, \qquad |\beta_{2,e}|L = \frac{\phi_{\mathrm{TL}}}{n} > 0. \tag{S14}$$

The remaining cross terms form the Fourier kernel in both space and time, while a smooth quadratic phase remains in the output coordinates.

Positive chirp ($\phi_{\mathrm{TL}} > 0$) thus focuses gain sidebands ($n > 0$), whereas negative chirp ($\phi_{\mathrm{TL}} < 0$) focuses loss sidebands ($n < 0$). At fixed beam energy and $|\phi_{\mathrm{TL}}|$, the temporal Fourier distance scales as $L_n = L_1/|n|$. For each selected order, we set $f_{\mathrm{m}} = L_n$ and place the sample at $z = L_n$ to match the spatial and temporal Fourier planes.

Here “focus” denotes the shared Fourier plane $z = L$ defined by Eq. (S14). For our $n = +1$ benchmark, this plane lies at $L = 0.966$ m. Because the incident Gaussian envelope has a finite Rayleigh length $z_{R0} = k_0\sigma_{x0}^2/2 = 4.732$ m, diffraction shifts its waist slightly upstream to $z = f_{\mathrm{m}}/[1 + (f_{\mathrm{m}}/z_{\mathrm{R0}})^2] = 0.927$ m. For this matched input, the RMS pulse duration also reaches its minimum at the Gaussian waist [Fig. S3(d)].

The matching condition in Eq. (S14) can also be derived in phase space. We introduce the coordinates $\mathbf{q} = (x, \tau)^T$ and their Fourier conjugates $\mathbf{p} = (k_x, -\Omega)^T$, consistent with the convention $\exp[i(k_x x - \Omega\tau)]$. The drift and lens blocks are

$$D = \mathrm{diag}(L/k_0, |\beta_{2,e}|L), \qquad Q_n = \mathrm{diag}(-k_0/f_m, -n/\phi_{\mathrm{TL}}) \tag{S15}$$

The transfer matrix for the spatial and temporal lenses followed by free drift is

$$M = \begin{pmatrix} I & D \\ 0 & I \end{pmatrix} \begin{pmatrix} I & 0 \\ Q_n & I \end{pmatrix} = \begin{pmatrix} I + DQ_n & D \\ Q_n & I \end{pmatrix}. \tag{S16}$$

Both factors are symplectic because $D$ and $Q_n$ are symmetric. The upper-left block $I + DQ_n$ vanishes precisely when Eq. (S14) is satisfied. At this plane, $\mathbf{q}_f = D\mathbf{p}_{\mathrm{in}}$, where $\mathbf{p}_{\mathrm{in}}$ denotes the Fourier variables before the lens phases are applied. Thus, the transverse wave number maps to position, $x_f = Lk_{x,\mathrm{in}}/k_0$, and the frequency detuning maps to arrival time, $\tau_f = -|\beta_{2,e}|L\Omega_{\mathrm{in}}$.

Figure S3 illustrates the effect of mismatched spatial and temporal focusing. We keep the initial $n = +1$ Laguerre–Gaussian envelope, the magnetic focal length, and the sample position fixed at $L = f_{\mathrm{m}} = L_1 = 0.966$ m. We vary only the strength of the time lens by multiplying its quadratic phase by a dimensionless factor $\eta_{\mathrm{TL}}$, with $\eta_{\mathrm{TL}} = 1$ corresponding to matched focusing. The temporal Fourier plane then lies at $L_{\mathrm{t}} = L/\eta_{\mathrm{TL}}$. Under quadratic propagation, the $x$-integrated intensity has a centered RMS duration

$$W_\tau(z) = (\sigma_{\tau 0}/\sqrt{2})\sqrt{(1 - \eta_{\mathrm{TL}} z/L)^2 + (dz/L)^2}.$$

Here $d = 2|\beta_{2,e}|L/\sigma_{\tau 0}^2 = 0.2041$. The RMS duration reaches its minimum at $z = L\eta_{\mathrm{TL}}/(\eta_{\mathrm{TL}}^2 + d^2)$ (0.927 m for matched focusing). At the sample plane, $W_\tau(L)$ depends on the squared mismatch $(1 - \eta_{\mathrm{TL}})^2$. Over-focusing ($\eta_{\mathrm{TL}} = 1.4$) and under-focusing ($\eta_{\mathrm{TL}} = 0.6$) therefore yield the same RMS duration. The relative Gouy phase shift between the spatial and temporal components changes sign across the matched condition, reversing the tilt of the two intensity lobes while preserving the phase winding of +1.

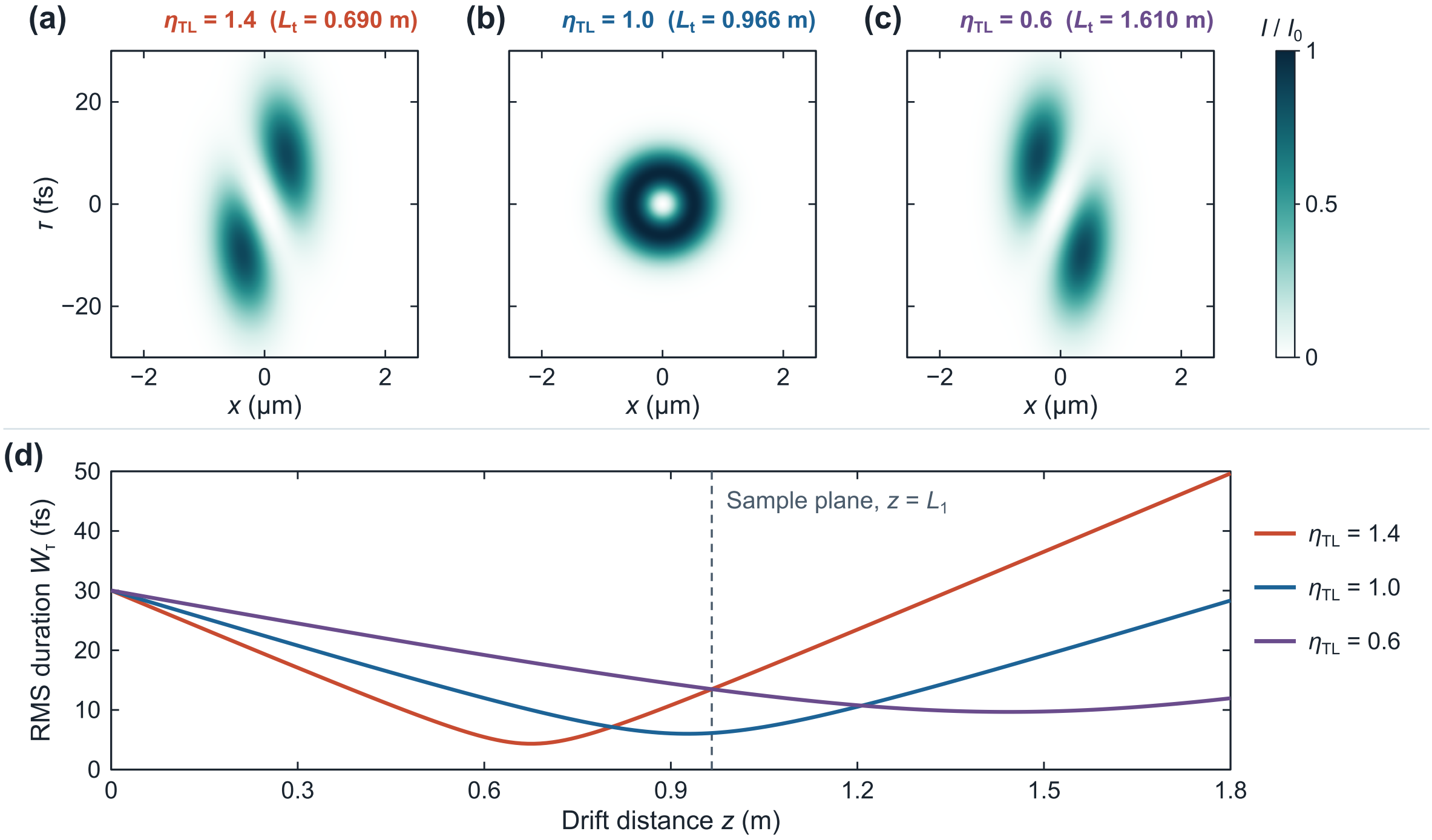

**Figure S3.** Effect of time-lens strength at a fixed spatial Fourier plane. **(a–c)** Sample-plane probability densities $I/I_0$ at $z = L_1 = f_{\mathrm{m}} = 0.966$ m for a prepared first-order Laguerre–Gaussian sideband ($n = +1$, 20 keV). The relative time-lens strengths $\eta_{\mathrm{TL}} = 1.4$, 1.0, and 0.6 place the temporal Fourier plane at $L_{\mathrm{t}} = 0.690$, 0.966, and 1.610 m, respectively. All three maps are normalized to the peak density $I_0$ in the matched case **(b**). **(d)** Analytical RMS duration $W_\tau(z)$ of the $x$-integrated intensity under second-order dispersion. The vertical dashed line marks the sample plane $z = L_1$. At this plane, FFT propagation including third-order vacuum dispersion yields $W_\tau = 13.48$, 6.13, and 13.48 fs for **(a)**, **(b)**, and **(c)**, respectively.

## The magnetic lens alone

Turning off the time lens ($\phi_{\mathrm{TL}}^{-1} = 0$) corresponds to $\eta_{\mathrm{TL}} = 0$ in Fig. S3 and isolates the effect of uncompensated vacuum dispersion [Fig. 2(d) of the main text]. Consider the first-order input $(x/\sigma_{x0} + i\tau/\sigma_{\tau 0})\exp(-x^2/\sigma_{x0}^2 - \tau^2/\sigma_{\tau 0}^2)$ focused solely by the magnetic doublet at $L = f_{\mathrm{m}}$. While the magnetic lens Fourier-transforms the spatial profile, the temporal profile evolves freely under vacuum dispersion. We define the dimensionless focal coordinates and dispersion ratio

$$u = \frac{x_f}{\sigma_{xf}}, \qquad v = \frac{\tau_f}{\sigma_{\tau 0}}, \qquad d = \frac{2|\beta_{2,e}|L}{\sigma_{\tau 0}^2}, \qquad \sigma_{xf} = \frac{2L}{k_0\sigma_{x0}}. \tag{S17}$$

Relative to their respective Gaussian fundamental modes, the spatial and temporal odd modes acquire Gouy phase shifts of $-\pi/2$ and $-\arctan d$, respectively. The spatial odd mode thus transforms to $-iu\exp(-u^2)$, whereas free dispersion maps the temporal odd component to $[iv/(1 + id)](1 + id)^{-1/2}\exp[-v^2/(1 + id)]$. Up to an overall complex factor and the spatial quadratic output phase, the focal wavepacket reads

$$\psi_{\mathrm{off}} \propto i\left(\frac{v}{1+id} - u\right)\exp\left[-u^2 - \frac{v^2}{1+id}\right]. \tag{S18}$$

At 20 keV, the relative Gouy phase shift increases the initial phase difference from 90° to 168.5°. The two components therefore interfere destructively where $u$ and $v$ have the same sign and constructively where their signs differ, producing two bright lobes separated by a tilted intensity trough. In the dispersionless limit $d \rightarrow 0$, the two terms cancel along the entire diagonal $v = u$, forming a tilted nodal line. At 20 keV, finite vacuum dispersion ($d \simeq 0.204$) keeps $1/(1 + id)$ complex, preventing complete cancellation away from the origin. Within the quadratic approximation, the real and imaginary parts of Eq. (S18) vanish simultaneously only at $u = v = 0$, where the phase singularity retains its winding of +1.

The spatial output phase omitted in Eq. (S18) contributes to the transverse OAM because $\langle x_f\tau_f\rangle \neq 0$. Restoring this phase and evaluating Eq. (S27) gives $\langle L_y^{\mathrm{int}}\rangle = \hbar/\gamma \simeq 0.96\hbar$ for this input, compared with $\simeq 1.00\hbar$ under matched focusing. Restoring the time lens also recovers the compact circular ring.

# Note S4. Focal radial profile and transverse angular momentum

Assume that the $y$ profile is separable. Before the quadratic lens phases are applied, we write the selected sideband envelope at the film as $A(\rho)e^{im\varphi}$ in the scaled $(x, \xi_{\parallel})$ plane ($\xi_{\parallel} = \gamma v_{\mathrm{e}}\tau$), with $x + i\xi_{\parallel} = \rho e^{i\varphi}$. At the common Fourier plane $z = L$ defined by Eq. (S14), the remaining cross terms of Eq. (S5) form a two-dimensional Fourier kernel $\exp[-i\kappa\rho\cos(\varphi - \varphi_f)]$ in polar focal coordinates $x_f + i\xi_{\parallel f} = \rho_f e^{i\varphi_f}$, with radial wave number $\kappa = k_0\rho_f/L$ and residual quadratic output phase $\Phi_{\mathrm{res}} = k_0(\rho_f^2 + y_f^2)/(2L)$. Using the Jacobi–Anger expansion and integrating over the input azimuth gives

$$\int_0^{2\pi} e^{im\varphi - i\kappa\rho\cos(\varphi - \varphi_f)}\, \mathrm{d}\varphi = 2\pi(-i)^{|m|} e^{im\varphi_f} J_{|m|}(\kappa\rho). \tag{S19}$$

For negative charges $m = -j$ ($j > 0$), the identity $J_{-j} = (-1)^j J_j$ gives $(-i)^{-j}J_{-j} = (-i)^j J_j$. Thus, the overall Fourier phase depends only on $|m|$, while the azimuthal phase retains the sign of $m$.

Matched focusing thus preserves the winding number $m$ and maps the radial envelope through an order-$|m|$ Hankel transform. The radial integration measure follows from $dx\, d\tau = \rho\, d\rho\, d\varphi/(\gamma v_e)$. For a Gaussian input envelope $\exp(-y^2/\sigma_{y0}^2)$ along $y$, the focused transverse factor is $G_y(y_f) = \exp(-y_f^2/\sigma_{yf}^2)$, with $\sigma_{yf} = 2L/(k_0\sigma_{y0})$. The focal wavepacket is then

$$\psi_f = C_m G_y e^{i\Phi_{\mathrm{res}} + im\varphi_f} \int_0^{\infty} A(\rho) J_{|m|}(\kappa\rho)\, \rho\, \mathrm{d}\rho. \tag{S20}$$

Here $C_m$ is a complex prefactor that absorbs all coordinate-independent factors, including $2\pi(-i)^{|m|}$ from Eq. (S19).

For a prescribed Laguerre–Gaussian (LG) input $A(\rho) = (\rho/\sigma_0)^{|m|}\exp[-(\rho/\sigma_0)^2]$, Weber's integral $\int_0^{\infty} r^{j+1} e^{-ar^2} J_j(br)\, dr = b^j (2a)^{-j-1} \exp[-b^2/(4a)]$ ($j = |m|$, $a = 1/\sigma_0^2$, and $b = \kappa$) yields a self-similar LG mode at the common focus. Setting $u_f = \rho_f/\sigma_f$ with $\sigma_f = 2L/(k_0\sigma_0)$ gives

$$\psi_f \propto G_y\, e^{i\Phi_{\mathrm{res}} + im\varphi_f} u_f^{|m|} e^{-u_f^2}, \qquad \sigma_{\tau f} = \frac{2|\beta_{2,e}|L}{\sigma_{\tau 0}}. \tag{S21}$$

For a Gaussian input with a purely azimuthal phase modulation, $A(\rho) = \exp[-(\rho/\sigma_0)^2]$, the radial integral in Eq. (S20) becomes $(\sqrt{\pi}\sigma_0^2/4)F_j(u_f)$. For $j = |m| > 0$ and $s = u_f^2/2$, we obtain

$$F_j(u_f) = u_f e^{-s}\left[I_{(j-1)/2}(s) - I_{(j+1)/2}(s)\right]. \tag{S22}$$

Here $I_\nu$ is the modified Bessel function of the first kind. Because $F_j(u_f) \propto u_f^{|m|}$ near the axis, the focused wavepacket retains a dark core with winding number $m$. Its radial intensity, however, exhibits broader power-law tails than that of the LG mode in Eq. (S21). Both profiles above assume prescribed radial amplitudes at the film.

## Angular momentum about the packet centroid

At fixed laboratory time $t$, we measure the coordinates relative to the centroid of the selected sideband. Consider a focal wavepacket whose amplitude $R[(u^2 + w^2)^{1/2}]$ is radially symmetric in the normalized laboratory coordinates $u = x/\sigma_{xf}$ and $w = \zeta/\sigma_{\zeta f}$ (including the LG, phase-only, and Bessel-projected modes). Here $\zeta = z - v_{\mathrm{e}}t = -v_{\mathrm{e}}\tau$, $\sigma_{\zeta f} = v_{\mathrm{e}}\sigma_{\tau f}$, and the laboratory aspect ratio $a = \sigma_{xf}/\sigma_{\zeta f} = \gamma\chi$ is related to the scaled-plane aspect ratio $\chi = \sigma_{xf}/(\gamma v_{\mathrm{e}}\sigma_{\tau f})$. Because $\zeta = -v_{\mathrm{e}}\tau$, the vortex phase $m\mathrm{arg}(x/\sigma_{xf} + i\tau/\sigma_{\tau f})$ becomes $m\mathrm{arg}(u - iw) = -m\mathrm{arg}(u + iw)$. In $(u, w)$ coordinates, the transverse rotation generator about the centroid reads

$$\frac{\hat{L}_y}{\hbar} = -i(\zeta\,\partial_x - x\,\partial_\zeta) = -i(a^{-1}w\,\partial_u - au\,\partial_w). \tag{S23}$$

When Eq. (S23) acts on $R[(u^2 + w^2)^{1/2}]\mathrm{exp}[i\Phi_{\mathrm{res}} - im\mathrm{arg}(u + iw)]$, the derivatives of both the real radial amplitude $R$ and the smooth quadratic phase $\Phi_{\mathrm{res}}$ yield integrands proportional to $uw$ that vanish upon averaging by reflection symmetry. Differentiating the vortex phase gives $m(au^2 + a^{-1}w^2)/(u^2 + w^2)$. Since $u^2/(u^2 + w^2)$ and $w^2/(u^2 + w^2)$ each average over angle to 1/2, we obtain the signed expectation value

$$\frac{\langle L_y^{\mathrm{int}} \rangle}{\hbar} = \frac{m}{2}(a + a^{-1}) = \frac{n\ell}{2}\left(\gamma\chi + \frac{1}{\gamma\chi}\right). \tag{S24}$$

For the ideal phase-only profile in Eq. (S22), the angular average is evaluated with a smooth radial cutoff before taking the infinite-radius limit.

At fixed laboratory time, the relation $\xi_{\parallel} = -\gamma\zeta$ implies that a wavepacket circular in scaled coordinates ($\chi = 1$) has a longitudinal width $\sigma_{\zeta f} = \sigma_{xf}/\gamma$ in the laboratory frame. Consequently, the OAM per unit topological charge at $\chi = 1$ equals $(\gamma + \gamma^{-1})\hbar/2$, increasing from $1.00\hbar$ at 20 keV to $1.11\hbar$ at 300 keV. The minimum OAM magnitude $|m|\hbar$ occurs at $a = \gamma\chi = 1$, where the laboratory widths are equal ($\sigma_{xf} = \sigma_{\zeta f}$).

# Note S5. Numerical propagation and readout

We simulate two-dimensional $(x, \tau)$ propagation on a uniform grid. The accompanying Mathematica notebooks reproduce the curves and fields in Figs. 1–4 and S1–S4. Figures 2–4 and S3 use prescribed Laguerre–Gaussian modes of charge $m = n\ell$ with the lens phases of Note S3, whereas Table S1 reports the sidebands projected directly from a single PINEM near field via Eq. (S11).

OpenAI Codex assisted in developing the Mathematica notebooks and Python scripts used for numerical calculations and cross-validation.

## Propagation, sampling, and OAM checks

We factor out the carrier $e^{-in\omega_L\tau}$ of each selected sideband and propagate its envelope in a frame moving with that sideband. We evaluate the propagation coefficients at the reference energy $E_0$. Using centered FFTs with a negative forward exponent and $\Omega$ equal to the negative of the discrete temporal angular frequency, vacuum drift over a distance $L$ multiplies each plane-wave component $\exp[i(k_x x - \Omega\tau)]$ by

$$H(k_x, \Omega; L) = \exp\left[-\frac{iLk_x^2}{2k_0} + \frac{iL\beta_{2,e}\Omega^2}{2} + \frac{iL\beta_{3,e}\Omega^3}{6}\right]. \tag{S25}$$

We retain third-order temporal dispersion but neglect the mixed spatio-chromatic term in Eq. (S3), whose magnitude is estimated below.

On our $N_x = N_\tau = 1024$ baseline grid for Figs. 2 and 3 ($W_x = 100\ \mu\text{m}$, $W_\tau = 1200\ \text{fs}$, $\Delta x = W_x/N_x \simeq 98\ \text{nm}$, $\Delta\tau = W_\tau/N_\tau \simeq 1.2\ \text{fs}$), keeping the phase difference between adjacent frequency samples below $\pi$ at the Nyquist edges gives the following conservative sampling limits for the quadratic propagation phases

$$L_{\text{max}} = \frac{W_x \Delta x}{\lambda_e} = 1.14\ \text{m}, \qquad D_{t,\text{max}} = \frac{W_\tau \Delta\tau}{2\pi} = 224\ \text{fs}^2. \tag{S26}$$

Both limits exceed the corresponding values for our $n = +1$ benchmark (0.966 m and 184.1 $\text{fs}^2$). Spectral multipliers $ik_x$ and $-i\Omega$ yield $\partial_x\psi$ and $\partial_\tau\psi$ respectively. Using $\partial_\zeta = -v_e^{-1}\,\partial_\tau$, we evaluate the intrinsic OAM about the wavepacket centroid

$$\hat{L}_y^{\text{int}} = (\zeta - \overline{\zeta})(\hat{p}_x - \overline{p}_x) - (x - \overline{x})(\hat{p}_\zeta - \overline{p}_\zeta). \tag{S27}$$

For Fig. 3(a), we fix $n = +1$ and vary $\ell$ to compare all four charges at the same focal plane. In a separate check at $\ell = +1$, the numerical OAM for $n = +1$ and $+2$ agrees with Eq. (S24) within $3.5 \times 10^{-5}\hbar$ for $\chi_0 = 0.45$, 0.70, 1, 1.5, and 2.2. The peak-normalized focal intensity profiles at $\tau = 0$ agree with Eq. (S21) within $4.4 \times 10^{-5}$.

To leading order in the sideband energy shift, the arrival-time difference relative to an unmodulated electron of energy $E_0$ is $\Delta\tau_n \simeq \beta_{2,e}L_n n\omega_L = -\phi_{\text{TL}}\omega_L$. Thus, all matched gain orders ($n > 0$) arrive approximately 433 fs earlier at their respective foci $L_n = L_1/n$. Reversing the optical chirp gives a delay of 433 fs for the $n = -1$ loss sideband.

## Readout model and benchmark tolerances

In Fig. 4(a) of the main text, we model instrumental broadening by convolving the ideal $n = +1$ spectrum $|\tilde{\psi}_{+1}(k_0\theta_x, \Delta E/\hbar)|^2$ with unit-area Gaussian responses in angle and energy. The ideal profiles along the two axes peak at $|\theta_x| = 2.66$ μrad and $|\Delta E| = 0.11$ eV on the numerical grid. At a fixed angular FWHM of 1 μrad, the central intensity is 9% of the ring maximum for a 25-meV energy FWHM. An energy FWHM of 0.20 eV, comparable to the 0.22-eV ring diameter, blurs the two peaks across $\Delta E = 0$ and raises this fraction to 62%.

In Fig. 4(b), we superpose the vortex wavepacket $\psi_n$ and a tilted, curvature-matched Gaussian reference $\psi_{\text{ref}}$ in the same sideband. The reference has a peak amplitude 0.70 times that of the signal and scaled $1/e$ radii of 2.4 and 1.7 μm for $n = +1$ and $+2$, respectively. A weak optical gate tags both wavepackets at delay $t_{\text{d}}$. Assuming full collection of the spectrally isolated, gate-tagged electrons, the background-subtracted counts are

$$N_\delta(x, t_d) = \iint H_x(x - x')G(t_d - \tau)\left|\psi_n(x', \tau) + e^{i\delta}\psi_{ref}(x', \tau)\right|^2 dx'\, d\tau.$$

Here $H_x$ and $G$ are normalized Gaussian functions describing the spatial response (0.10 μm FWHM) and the effective temporal response (3 fs FWHM), respectively. For four equal exposures, we step the reference electron phase $\delta$ through $0$, $\pi/2$, $\pi$, $3\pi/2$ by advancing the reference laser phase by $\pi/(2n)$ per step. The resulting combination

$$Q = \frac{(N_0 - N_\pi) + i(N_{\pi/2} - N_{3\pi/2})}{4}$$

recovers the spatially and temporally averaged complex cross term $\psi_n\psi_{\text{ref}}^*$. Its net phase change along a counterclockwise contour enclosing the vortex core region is $2\pi m$.

At our 20-keV benchmark ($v_{\text{e}} = 0.27c$, $\lambda_{\text{e}} = 8.59$ pm, $\beta_{2,\text{e}} = -190.6$ $\text{fs}^2/\text{m}$, $\beta_{3,\text{e}} = 9.6 \times 10^{-3}$ $\text{fs}^3/\text{m}$), the $n = +1$ focus ($L_1 = 0.966$ m) has Gaussian envelope $1/e$ radii of 0.73 μm in space and 8.7 fs in time, corresponding to a longitudinal laboratory width of 0.71 μm. Before instrumental broadening, the $x$-integrated temporal intensity profiles have FWHMs of 18.1 and 11.4 fs for $n = +1$ and $+2$, respectively. For $n = +1$, the characteristic diffraction and dispersion lengths at the common Fourier plane are both approximately 0.20 m.

For the Gaussian lines in Fig. 1(c) (1.55-eV spacing and 0.20-eV FWHM), a 0.90-eV energy slit centered on the $n = +1$ sideband transmits less than $10^{-4}$ of the integrated intensity of either neighboring line. For identical coils with magnetic field integrals proportional to current, matching the two current magnitudes to within $|\delta I|/I < 10^{-4}$ keeps the residual Larmor rotation below $10^{-3}$ deg [Eq. (S13)]. Operating with at most one electron per pulse eliminates intrapulse space-charge broadening.

## Objective spherical aberration and optical pupil compensation

At our benchmark convergence half-angle $\theta_* = \sigma_{x0}/L_1 = 3.72$ μrad and bandwidth $\Omega_* = 2/\sigma_{\tau f}$, both the cubic dispersion retained in Eq. (S25) and the mixed spatio-chromatic term in Eq. (S3) omitted from Eq. (S25) contribute only $|\Phi_3| = |\beta_{3,e}|L_1\Omega_*^3/6 \simeq 1.9 \times 10^{-5}$ rad and $|\Phi_{\text{mix}}| = L_1\Omega_*\theta_*^2/(2v_e) \simeq 1.9 \times 10^{-5}$ rad. Likewise, an electron lens with spherical-aberration coefficient $C_s$ adds a pupil phase $\Phi_s(\theta) = k_0C_s\theta^4/4$ ($\theta \simeq R/b$ for pupil radius $R$ and image distance $b$), which is negligible ($3.5 \times 10^{-13}$ rad) at $\theta_*$ even for $C_s = 10$ mm. Focusing to subnanometer dimensions requires much larger convergence angles. At 10 mrad, $\Phi_s$ reaches 18 rad for $C_s = 10$ mm and 1.83 rad for $C_s = 1$ mm. Because $\Phi_s(\theta)$ depends on the spatial angles ($\theta_x$, $\theta_y$) but is independent of $\Omega$, it breaks space–time symmetry at the focus.

Figure S4 isolates the effect of spherical aberration for a 20-keV objective with $C_s = 1$ mm and a Gaussian pupil of angular radius $\alpha = 10$ mrad (ideal field radius $\sigma_{xf} = 2/(k_0\alpha) = 0.27$ nm). We assume that an upstream temporal relay places the temporal focus ($\sigma_{\tau f} = 8.7$ fs) at the image plane ($b = 1$ mm). For both rows, we select the $n = +1$ sideband and prescribe the pupil–frequency states $(q_x - ip)^m \exp(-q_x^2 - q_y^2 - p^2)$, where $q_j = \theta_j/\alpha$ and $p = \Omega\sigma_{\tau f}/2$.

For $m = +1$, odd parity preserves the central zero despite the distortion of the surrounding ring [three-dimensional mode overlap $F = 0.332$, Fig. S4(a)]. For $m = +2$, however, $\Phi_s$ breaks the cancellation between spatial and temporal second moments at the origin, splitting the doubly charged core into two singly charged vortices at $(x, \tau) \simeq \pm(0.084$ nm, $4.7$ fs). Each carries charge +1, preserving a net phase winding of $+4\pi$ around both cores [$F = 0.191$, Fig. S4(b)].

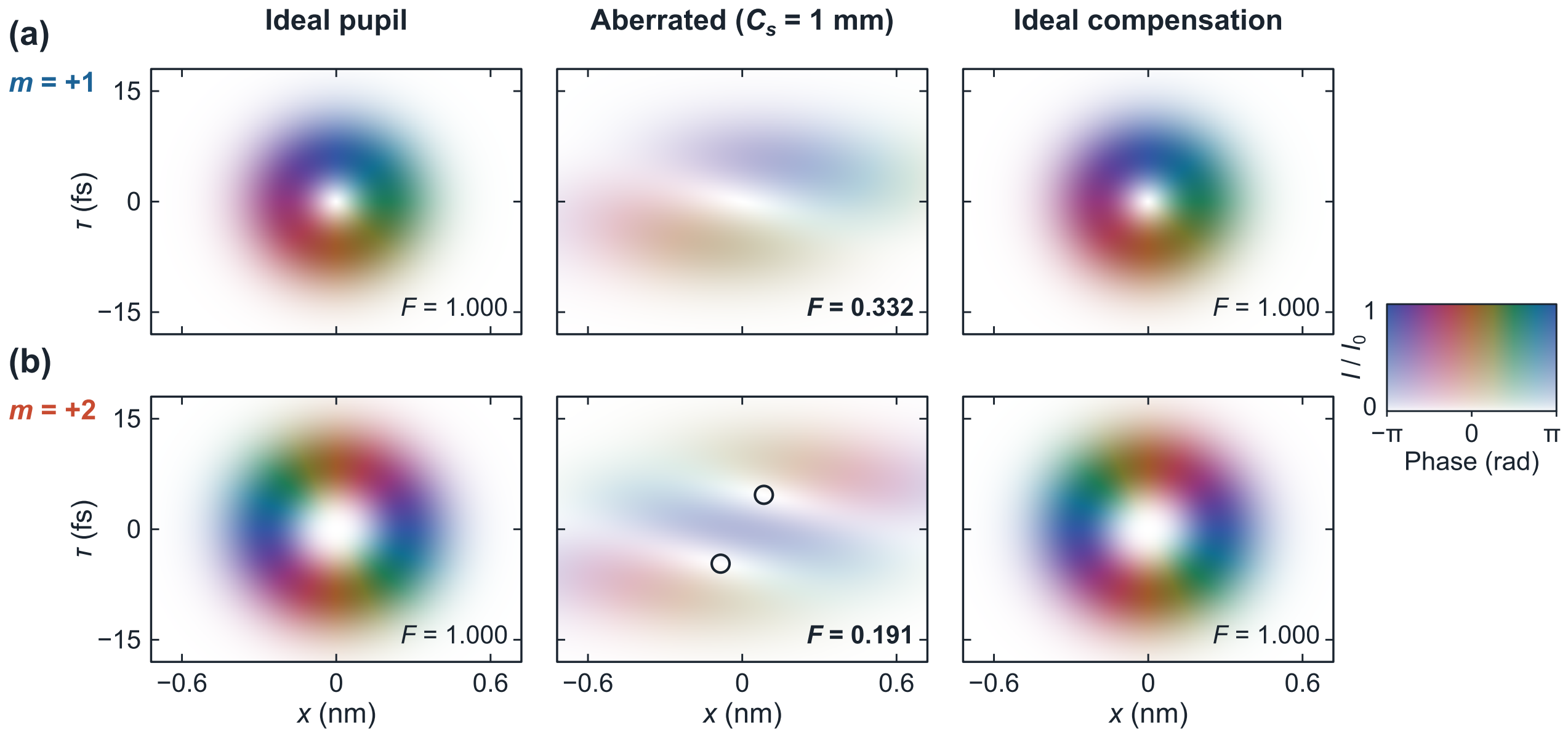

**Figure S4.** Spherical aberration and ideal optical phase compensation for 20-keV electron spatiotemporal vortices. Both rows correspond to the $n = +1$ sideband, with prescribed charges **(a)** $m = +1$ and **(b)** $m = +2$. The maps show $y = 0$ sections at the common focus for a Gaussian pupil with a $1/e$ angular radius of 10 mrad (40-mm object distance, 1-mm image distance, matched temporal focus $\sigma_{\tau f} = 8.7$ fs). Columns compare an ideal pupil, spherical aberration with $C_s = 1$ mm [$\Phi_s(\alpha) = 1.83$ rad], and ideal pupil-phase cancellation. Open circles in (b) mark the two singly charged vortices at $\pm(0.084$ nm, $4.7$ fs). $F$ denotes the squared normalized overlap with the ideal mode in all three dimensions. Hue encodes phase and color saturation scales as $(I/I_0)^{0.65}$ relative to each row's ideal peak $I_0$.

The PINEM preparation film can also serve as a photonic aberration corrector (Ref. [16] of the main text). With the film in a plane conjugate to the objective pupil, a film radius $r$ maps to a pupil radius $R(r) = |M|r$. Adding the optical near-field phase $\delta \arg g(r) = -\Phi_s[R(r)/b]/n$ imprints the compensating phase $n\, \delta \arg g = -\Phi_s$ on the selected nonzero sideband. Exact cancellation across the pupil restores $F = 1$ in the ideal model (Fig. S4, right column). In practice, a maximum writable optical phase gradient $q_{\max}$ restricts the correctable aperture to $\theta^3 \leq |n|bq_{\max}/(|M|k_0|C_s|)$, and a static spatial phase plate cannot cancel chromatic defocus $k_0|\delta f(\Omega)|\theta^2/2$ across the coherent bandwidth of the packet.

## Multiple sidebands projected from a single PINEM field

Whereas Fig. 2 benchmarks propagation with prescribed LG inputs, we now consider the simultaneous generation of multiple vortex sidebands from an initially Gaussian electron wavepacket. A single chirped optical vortex ($\ell = +1$) drives the PINEM interaction described by Eq. (S11). In normalized scaled coordinates $R = (x^2 + \xi_{\parallel}^2)^{1/2}/\sigma_{x0}$ and $\varphi = \arg(x + i\xi_{\parallel})$, the incident electron envelope and the first-order LG optical near field are specified by

$$\psi_{\text{in}} = e^{-R^2}, \qquad |g(R)| = 1.15\sqrt{2e}\, R e^{-R^2}, \qquad \Phi_g = \varphi - \frac{\tau^2}{2\phi_{\text{TL}}}. \tag{S28}$$

Here $e$ is Euler's number, and the factor $\sqrt{2e}$ sets the peak coupling to $|g|_{\text{max}} = 1.15$ at $R = 2^{-1/2}$. Projecting onto the $n$th sideband and removing its carrier gives the electron envelope at the film $A_n(R)e^{in\Phi_g}$, with radial amplitude and integrated conversion yield

$$A_n(R) = e^{-R^2} J_n(2|g(R)|), \qquad P_n = \frac{\int_0^\infty R\, |A_n(R)|^2 \, \mathrm{d}R}{\int_0^\infty R\, e^{-2R^2} \, \mathrm{d}R}. \tag{S29}$$

Because $J_n(2|g(R)|) \propto R^{|n|}$ near $R = 0$, each nonzero sideband acquires an order-$|n|$ zero directly at the film. We propagate the $n = +1$ and $+2$ sidebands separately using Eq. (S25), matching the magnetic focal length to the corresponding temporal focal distance $f_m = L_n = L_1/n$. Both sidebands form dark-core rings with the expected windings and intrinsic OAM values given by Eq. (S24) for $\chi = 1$. The distinct Bessel weights $J_1$ and $J_2$ shift the focal ring peak radii outward to 0.69 and 0.62 μm, respectively, compared with $\sigma_{xf}(|m|/2)^{1/2} = 0.52$ and 0.37 μm for prescribed LG inputs (Table S1).

**Table S1.** Integrated yields and matched focusing of electron vortex sidebands generated by a single $\ell = +1$ PINEM field [Eqs. (S28)–(S29)] at 20 keV.

| Sideband $n$ | Matched drift $L_n$ (m) | Yield $P_n$ | Winding $m$ | Ring peak radius (μm) | Intrinsic OAM ($\hbar$) |
| --- | --- | --- | --- | --- | --- |
| +1 | 0.966 | 29.0% | +1 | 0.69 | 1.0 |
| +2 | 0.483 | 10.9% | +2 | 0.62 | 2.0 |

Temporal compression requires preserving the coherent bandwidth of each selected electron wavepacket downstream of the preparation film. An uncorrelated spread $\Delta E_{\text{gun}}$ in the incident carrier energies, however, produces shot-to-shot arrival-time variations of $\delta\tau_{\text{jit}} = |\beta_{2,\text{e}}| L_n \Delta E_{\text{gun}}/\hbar$. At 20 keV, an incident carrier-energy spread of 0.20 eV (FWHM) introduces arrival-time jitter of 56 fs for $n = +1$ and 28 fs for $n = +2$. Reducing the carrier-energy spread to 10 and 20 meV, respectively, limits this contribution to approximately 2.8 fs (FWHM) in both cases. For independent Gaussian responses, the source-induced jitter and the optical gate duration add in quadrature, together determining the effective temporal resolution in Fig. 4(b).